\documentclass[a4paper,11pt]{article}
\usepackage{jheppub} 
\usepackage{lineno}
\usepackage{physics}
\usepackage[version=4]{mhchem}
\usepackage{natbib}
\usepackage{adjustbox}
\usepackage{float}
\usepackage{bbold}
\usepackage{booktabs}
\usepackage{appendix}
\usepackage[svgnames]{xcolor}
\usepackage{xspace}
\usepackage{multirow}
\usepackage{hyperref}
\usepackage{fontawesome5}
\usepackage[normalem]{ulem}

\newcommand{\ktyr}{$\mathrm{kton}\cdot\mathrm{yrs}$\xspace}
\newcommand{\ktMWyr}{$\mathrm{kton}\cdot\mathrm{MW}\cdot\mathrm{yrs}$\xspace}

\preprint{IFT-UAM/CSIC-26-170}

\title{A Solar Boost to New Physics searches at Future Neutrino Oscillation Experiments
\textcolor{BlueViolet}{\href{https://github.com/Alberto-S-V/Solar_neutrinos_in_DUNE_and_JUNO}{\faGithub}}}

\author[a]{Pilar Coloma}
\author[b,c]{, Alberto Sánchez-Vargas}
\affiliation[a]{Instituto de Física Teórica UAM-CSIC, Calle Nicolás Cabrera 13-15, Campus de Cantoblanco, 28049 Madrid, Spain}
\affiliation[b]{Instituto de Física Corpuscular UVEG-CSIC, Calle Catedrático José Beltrán 2, 46980 Paterna, Spain}
\affiliation[c]{Departamento de F\'isica Teórica, Universidad de Valencia, 46100 Burjassot, Spain}

\emailAdd{pilar.coloma@ift.csic.es, alberto.sanchez-vargas@uv.es}

\abstract{Thanks to their much larger statistics, better characterization of the neutrino fluxes, and excellent detection capabilities, the upcoming generation of neutrino experiments will be in an excellent position to search for possible deviations in the oscillation pattern due to new physics. On one hand, JUNO has recently started data taking with reactor neutrinos and will collect a large solar neutrino sample in the coming years. On the other hand, while DUNE was primarily designed for the detection of multi-GeV neutrinos produced from a conventional neutrino beam, its very low detection threshold potentially makes it suitable to observe solar neutrinos with energies above 5~MeV. This work derives the ultimate sensitivity to new effective NC-like interactions with quarks and electrons (obtained either from effective operators, or in theories with light $U(1)'$ bosons), from the combination of long-baseline and solar neutrino data at DUNE and JUNO. We also make publicly available the code developed in this work. 
}

\begin{document}
\maketitle
\flushbottom

\section{Introduction}
\label{sec:intro}

During the past 25 years we have witnessed how the field of neutrino oscillation phenomenology, which was sparked by accident, has drastically evolved. Thanks to an active and wide experimental neutrino program we have successfully measured neutrino oscillations in vacuum and in matter, and using neutrinos from the Sun, the atmosphere, and from artificial sources such as reactors and meson-decay neutrino beamlines (for a summary of the most relevant results available, see e.g. Refs.~\cite{Esteban:2024eli,Capozzi:2025wyn,deSalas:2020pgw}).
The sensitivity of the current generation of experiments has enabled searches for (sub-leading) three-family effects, with emerging hints for CP violation and the octant of $\theta_{23}$. At the same time, the combination of atmospheric and reactor experiments already points to a $\gtrsim 3\sigma$ determination of the neutrino mass ordering~\cite{Eller:2026urd, Jin:2026ejo} thanks to the combination of precise measurements of the atmospheric and solar mass splittings~\cite{Nunokawa:2005nx,deGouvea:2005hk,Choubey:2003qx}, and global fits to neutrino data may lead to a larger statistical significance within a very short timescale~\cite{Esteban:2026phq, Capozzi:2025ovi, Beccaria:2026uzw}. However, a future generation of neutrino experiments will in any case be needed to unambiguously answer these questions: Hyper-Kamiokande~\cite{Hyper-Kamiokande:2018ofw} and the Deep Underground Neutrino Experiment~\cite{DUNE:2020ypp} (DUNE), already under construction, will start taking data within the next 5-10 years. 

The main purpose of DUNE is the study of long-baseline neutrino oscillations (DUNE-LBL). Thanks to its intense source and to a combination of near and far detector measurements, DUNE-LBL aims at a precise determination of the neutrino oscillation probabilities in the appearance and disappearance channels for both neutrinos and antineutrinos, with the ultimate goal of unveiling the neutrino mass ordering and a CP violating signal in neutrino oscillations. Nonetheless, its four far detector modules (with a total fiducial mass of 40~kton) will also collect large samples of atmospheric neutrino data, solar neutrinos and, possibly, supernova neutrinos, leading to a much wider and rich physics program. In the case of solar neutrinos, several challenges need to be faced in order to sufficiently reduce the expected background levels. Nonetheless, preliminary work~\cite{Parsa:2022mnj,Capozzi:2018dat,Zhu:2018rwc} in this direction has shown that a combination of different strategies (including adequate detector shielding, good energy resolution, a good purification system and/or pulse-shape discrimination techniques, among others) is enough to grant access to the energy window between 5 and 20 MeV, where the $^8\mathrm{B}$ and \emph{hep} components of the solar neutrino flux reside. In particular, the authors of Ref.~\cite{Capozzi:2018dat} showed that, with adequate shielding, DUNE would have the potential to become a future solar neutrino observatory (see also Ref.~\cite{Meighen-Berger:2024xbx}). 

Besides DUNE, a major (and key) player in neutrino oscillations for the next decade will be the Jiangmen Underground Neutrino Observatory (JUNO), an experiment with a multi-purpose 20-kton detector which started taking data in 2025. Its main physics goal is the determination of the neutrino mass ordering with reactor data, through precision measurements of the interference between the solar and atmospheric oscillation amplitudes entering the electron antineutrino survival probability~\cite{Petcov:2001sy,Choubey:2003qx}. However, reactor neutrino data at JUNO will also allow it to measure the solar neutrino parameters with high accuracy~\cite{JUNO:2022mxj}, as recently demonstrated with impressive results based on just 60 days of data~\cite{JUNO:2025gmd}. In addition to detecting reactor neutrinos, JUNO is also capable of detecting neutrinos from a variety of terrestrial and astrophysical sources, including core-collapse supernovae, geoneutrinos and solar neutrinos~\cite{JUNO:2015zny}. In this regard, it is worth stressing that the measurement of solar neutrinos at JUNO will also be affected by very large backgrounds from natural radioactivity, muon spallation, and reactor neutrinos~\cite{JUNO:2020hqc}, specially severe at low recoils. Nonetheless, these can be sufficiently mitigated to successfully carry out a solar neutrino analysis as shown in Ref.~\cite{JUNO:2020hqc} (see also Ref.~\cite{Nairat:2025sju}).

As shown in Refs.~\cite{Capozzi:2018dat,Meighen-Berger:2024xbx}, the precision on the solar neutrino oscillation parameters using solar neutrino data at both DUNE and JUNO will be surpassed by that obtained using JUNO reactor data (and with all probability in a shorter timescale, as demonstrated by the impressive results in Ref.~\cite{JUNO:2025gmd}). Nonetheless, it is still worth addressing whether the two experiments can somehow provide complementary information for additional observables. This is precisely the scope of this work where, unlike in Refs.~\cite{Capozzi:2018dat,Meighen-Berger:2024xbx}, we will focus on the potential use of solar neutrinos to search for \emph{new interactions} at both DUNE and JUNO. Specifically, we will focus on the study of neutral-current Non-Standard Interactions (NSI) between neutrinos and matter. A first step in this direction has been presented in Ref.~\cite{Nairat:2025qxd}, where the authors studied how the addition of JUNO solar data would alleviate the impact that NSI would have on the determination of the mass ordering at DUNE. Instead, here we will carry out an in-depth analysis of the sensitivity to Beyond-the-Standard-Model (BSM) physics for both experiments. Our aim is to show how (and by how much) the addition of solar neutrino samples (at both DUNE and JUNO) will boost their ultimate sensitivity to new physics, thanks to important synergies between different data sets. 

Before moving on it is worth stressing that a third important player for the future of neutrino oscillations is the Hyper-Kamiokande (HK) experiment~\cite{Hyper-Kamiokande:2018ofw}. HK will collect a large sample of solar and atmospheric neutrinos, and will also serve as the detector for the Tokai-to-Hyper-Kamiokande (T2HK) experiment~\cite{Hyper-Kamiokande:2018ofw}. The potential of HK to study NSI using solar neutrinos has been partially studied in Refs.~\cite{Liao:2017awz, Martinez-Mirave:2021cvh}. The same formalism applied here could also be used to study the combined sensitivity of HK to NSI, using a combination of LBL and solar neutrino data. However, we stress that the baseline of T2HK is much shorter than that of DUNE, making the latter better suited for the study of NSI in propagation (see e.g. Ref.~\cite{Coloma:2015kiu}). For this reason we focus here on the study of the physics potential of DUNE instead. We also mention in passing that both DUNE and HK will collect a large sample of atmospheric neutrino data, which would also be sensitive to the existence of new neutrino interactions (see e.g. Ref.~\cite{Kelly:2017kch}). We leave their study for future work.

The paper is structured as follows. Section~\ref{sec:theory} includes an overview of the NSI operators in the so-called Weak Effective Field Theory (WEFT), as well as a brief discussion outlining how the results obtained in this framework can be matched onto two well-motivated gauge-invariant scenarios leading to NSI: Standard Model Effective Field Theory (SMEFT) and $U(1)'$ models with light mediators. Section~\ref{sec:impact} presents the main phenomenological implications due to the existence of new NC-like interactions in the neutrino sector, including the possible effects on oscillations and neutrino detection. It also includes a detailed discussion on the implementation of the transition probabilities for solar neutrinos, which have been computed using the density matrix formalism. Section~\ref{sec:simulation} presents our simulation details, while Sec.~\ref{sec:chi2} describes the $\chi^2$ implementation and the treatment of nuisance parameters in our numerical analysis. The main results of this work are presented in Section~\ref{sec:results}, while a summary of these and our conclusions are given in Sec.~\ref{sec:summary}. Appendices~\ref{app:Omat}, \ref{app:degeneracy}, \ref{app:CCxsec}, \ref{app:sens-solarparams} and \ref{app:DN} contain more technical aspects of the analysis and the parametrization used.

\section{Theoretical framework}
\label{sec:theory}

\subsection{Non-Standard neutrino Interactions (NSI)}

In the search for new physics (NP) at low energies, two main effective field theory (EFT) approaches are commonly used. The so-called \emph{top-down} approach starts from a specific underlying model, derives its complete Lagrangian, and integrates out heavy particles at energies below the new physics scale. This produces an effective Lagrangian with operators and Wilson coefficients that are fully determined by the chosen model, where correlations among different operators may be present. 

By contrast, the so-called \emph{bottom-up} approach makes no assumptions about the underlying high-energy theory. Instead, it constructs the most general effective Lagrangian by including all higher-dimensional operators allowed by the symmetries of the Standard Model (SM). Thus, experimental results obtained within this framework can later be reinterpreted within a wide range of specific models. Logic dictates that the operators with the lowest dimension would be easiest to probe, given that they are suppressed with fewer powers of the new physics scale. Interestingly, the only $d=5$ operator that can be built using the SM particle content is the Weinberg operator~\cite{Weinberg:1979sa}, which gives neutrinos a mass. At $d=6$, four-fermion operators would enter in the expansion: these are commonly referred to as Non-Standard neutrino Interactions, or NSI~\cite{Wolfenstein:1977ue,Valle:1987gv,Guzzo:1991hi}. In the so-called Weak Effective Field Theory (WEFT), these include operators of the form
\begin{equation}
    \mathcal{L}_{\rm NC, NSI} = -2\sqrt{2}G_F\sum_{f, P, \alpha, \beta} \varepsilon^{f,P}_{\alpha\beta}( \bar{\nu}_\alpha\gamma^{\mu}P_L\nu_\beta ) ( \bar{f}\gamma^{\mu} P f ) ,
    \label{eq:nsi}
\end{equation}
where $f = e, u, d$ for electrons, up or down quarks, $P=P_R, P_L$ is the chiral projector operator and $\alpha, \beta= e, \mu, \tau$ stands for the flavor of the neutrino that participates in the interaction. The operators in Eq.~\eqref{eq:nsi} would induce new neutral-current (NC) interactions between neutrinos and matter fermions, and are normalized so that the size of the NSI coefficient describes the relative strength of the interactions considered with respect to the SM weak interaction. While the flavor-conserving  $(\alpha=\beta)$ NSI parameters are real, the Wilson coefficients for the operators with $\alpha\neq\beta$ may be complex and are parameterized as $\varepsilon_{\alpha\beta} = \mid\!\varepsilon_{\alpha\beta} \!\mid e^{-i\phi_{\alpha\beta}}$, where $\phi_{\alpha\beta}$ stand for the new CP phases associated to the interactions that do not preserve the neutrino flavor. 

For the discussion it is also relevant to introduce the purely vector and axial-vector combinations of NSI operators, as
\begin{align}
    \varepsilon_{\alpha\beta}^{f,V} \equiv \varepsilon_{\alpha\beta}^{f,L} + \varepsilon_{\alpha\beta}^{f,R} \, , \label{eq:vecNSI} \\    
    \varepsilon_{\alpha\beta}^{f,A} \equiv \varepsilon_{\alpha\beta}^{f,L} - \varepsilon_{\alpha\beta}^{f,R} \, . \label{eq:axNSI}
\end{align}
These have different phenomenological implications. While axial-vector NSI only affect neutrino detection based on neutral-current processes, such as neutrino elastic scattering on electrons (ES), vector NSI may also impact the propagation of neutrinos in matter and leave an imprint on the oscillation probabilities.    

At the same order in the expansion, besides the operators in Eq.~\eqref{eq:nsi} the WEFT would also include operators leading to charged-current (CC) NSI since, in all generality, all operators allowed at a given order in the expansion should be considered simultaneously. Prior works considering CC operators with a vector Lorentz structure within the WEFT have shown that neutrino oscillation experiments will most likely not be able to compete with the stringent bounds set by meson decay measurements, electroweak precision data, or charged lepton flavor violation searches, which are much better suited for this task (see e.g. Refs.~\cite{Kopp:2025ffx, Gonzalez-Alonso:2026sgl, Falkowski:2019xoe, Blennow:2016etl, Blennow:2015nxa, Cherchiglia:2023aqp, Chaves:2021kxe} for relevant works in this direction). Conversely, neutrino oscillation and scattering experiments offer the best avenue to search for NC-NSI operators, which are much harder to constrain using other probes~\cite{Davidson:2003ha, Biggio:2009nt, Biggio:2009kv}. For these reasons, throughout this work we will focus on NC-NSI operators, assuming that CC-NSI coefficients are negligible. In Sec.~\ref{sec:res-SMEFT} we will discuss the validity of this approximation in more general scenarios.

\subsection{Possible gauge-invariant frameworks leading to NSI at low energies: flavor-conserving examples}

Although the NSI framework is very general, the operators written in Eq.~\eqref{eq:nsi} are not invariant under the SM gauge group. The question of whether gauge-invariant frameworks may lead to observable NSI effects in neutrino experiments (without being in conflict with bounds from other observables) is of high relevance. In fact, previous works have shown that it is challenging to obtain a UV-complete realization leading to large NSIs at tree level (see e.g. Refs.~\cite{Gavela:2008ra, Antusch:2008tz}). However the results derived in such works have important caveats: 
\begin{itemize} 
\item First, cancellations among different operators may lead to a suppression in charged lepton observables, while rendering NSI effects in neutrino processes observable. While this may look fine-tuned \emph{a priori}, such cancellations may be justified in certain scenarios (if stemming from an underlying symmetry at high energies, for example) and therefore should be allowed in a completely model-independent analysis. This is precisely the approach followed in most SMEFT analyses, where all operators compatible with the SM gauge symmetry are often included at once in the Lagrangian, allowing for possible cancellations between them. 
\item Second, the argument outlined above often focuses on operators involving electrons or muons, which are indeed subject to tight laboratory constraints. However, analogous bounds on operators involving $\tau$ leptons are generally much looser due to the inherent difficulties of producing (and detecting) $\tau$ leptons in the laboratory. As shown in Ref.~\cite{Coloma:2024ict} it is precisely for such operators where neutrino data is most useful in the context of SMEFT fits. 
\item Third, it may very well be that the new physics does not live at high energies (above the electroweak scale) and instead is feebly coupled, with new particles and interactions that are below the electroweak (EW) scale. In this case, the use of EFT in the computation of oscillation probabilities (and even scattering processes in the laboratory) is justified, as long as the momentum transfer involved is much smaller than the mass of the mediator. For sufficiently small couplings the bounds from laboratory searches for new mediators may thus be evaded. Conversely, observable effects in oscillations may still take place for sufficiently light mediators since the new physics effects on the matter potential enter as $g^\prime/M_{Z'}$, see, e.g. Ref.~\cite{Farzan:2015doa}. Along the past decade, several works have been put forward with seemingly viable models leading to both flavor-conserving and flavor-violating interactions, see e.g. Refs.~\cite{Babu:2017olk, Farzan:2015hkd, Farzan:2016wym, Bernal:2022qba}.   
\item Finally, NSI may still be generated at the loop level. As an example, the authors of Ref.~\cite{Babu:2019mfe} have shown how NSI can be successfully obtained in UV-complete models leading to radiative neutrino masses. We highlight that these are particularly well-motivated as they provide a possible explanation for the smallness of neutrino masses. 
\end{itemize}

In light of the discussion above, and to put our results in a wider context, we will provide below two illustrative examples. First, we will briefly discuss how the operators obtained in the SMEFT can be matched to the NSI framework; next, we will discuss the case of $U(1)'$ models gauging a combination of baryon and lepton numbers, where the new interaction is mediated by a (flavor-conserving) $Z'$ boson with a mass in the $\mathcal{O}(\mathrm{MeV}-\mathrm{GeV})$ range.

\subsubsection*{From NSI to SMEFT}

The SMEFT framework refers to the most general effective Lagrangian that can be built with the same particle content as the SM and respecting its full gauge symmetry, including higher-dimensional operators generated by new physics above the EW scale. At energies below the EW scale the relevant Lagrangian is the one obtained once all heavy SM particles are integrated out from the theory (the so-called WEFT), which would include the NSI operators of interest in this work. The matching conditions between the two theories at the EW scale reveal how, at low energies, a given NSI operator receives multiple contributions from SMEFT operators. Such matching conditions also show that, in all generality, SMEFT operators will generate simultaneously CC and NC operators at low energies, which would affect not only the processes considered in this work but also neutrino production and detection via CC interactions. 

The arguments outlined above seem to indicate that a valid analysis for neutrino NSI should be carried out including how the new physics affects both CC and NC interactions simultaneously. Such analysis would require a much larger number of coefficients to be included simultaneously in the fit, making the problem intractable from the computational point of view. Fortunately, the results obtained for NC-NSI alone are still valuable in the SMEFT context under certain approximations, as discussed in detail in Ref.~\cite{Coloma:2024ict}. In particular it has been shown that, in the lepton-flavor conserving scenario, neutrino data helps to constrain some of the so-called \emph{flat} directions in the SMEFT parameter space~\cite{Breso-Pla:2023tnz, Coloma:2024ict} (see also~\cite{Altmannshofer:2018xyo, Cherchiglia:2023aqp}).  

In the context of DUNE, recent studied in the SMEFT context have been carried out in Refs.~\cite{Cherchiglia:2023aqp, Kopp:2025ffx}, where nonetheless only DUNE-LBL was studied. A detailed calculation of the sensitivity of future solar neutrino data to SMEFT operators, including all possible (CC and NC) interactions simultaneously, is technically very challenging and falls beyond the scope of the present work. Instead, here we will briefly outline the potential improvement on SMEFT constraints that would be expected from future JUNO-sol and DUNE-sol data, identifying which are the most promising avenues for future work in this direction.

\subsubsection*{NSI in $U(1)'$ models with light mediators}

The second example considers an extended gauge symmetry with a new $U(1)'$, mediated by a new neutral vector boson $Z'$ with mass $M_{Z'}$. Throughout this work we will conservatively assume that the mixing between the $Z'$ and the SM gauge bosons is negligible (for a discussion on the implications of kinetic and mass mixing see e.g. Ref.~\cite{Heeck:2018nzc}). Thus, the relevant interaction terms between the new gauge boson, the neutrinos, and the fermions present in ordinary matter are
\begin{equation}
    \mathcal{L}_{\text{matter}}^{Z'} = - g^\prime \left( 
    q_u \, \bar{u} \gamma^{\rho} u 
    + q_d \, \bar{d} \gamma^{\rho} d 
    + q_e \, \bar{e} \gamma^{\rho} e 
    + \sum_{\alpha=e,\mu,\tau} q_{\nu_\alpha} \, \bar{\nu}_\alpha \gamma^{\rho} P_L \nu_\alpha 
    \right) Z'_{\rho} \, ,
\end{equation}
where $g^\prime$ is the gauge coupling of the new interaction, while $q_f, q_{\nu_\alpha}$ stand for the corresponding charges of fermion $f$ and $\nu_\alpha$ ($\alpha=e,\mu,\tau$). Such interactions can be generated in anomaly-free UV-complete models including only SM particles plus right-handed neutrinos~\cite{He:1990pn,Allanach:2018vjg,Araki:2012ip}. In addition, requiring the quark charges to be the same for all families avoids the generation of flavor-changing neutral-currents, which are tightly constrained. In this case it can be shown that there are only three independent linear combinations of the above charges, which lead to particularly interesting $U(1)'$ models. A well-known example is the famous $B-L$ model; however other possibilities such as $B-3L_\alpha$ or $L_\alpha - L_\beta$ are also possible. Recent compilations of bounds for this subclass of $U(1)'$ models can be found, e.g., in  Refs.~\cite{Bauer:2018onh,Coloma:2020gfv,DeRomeri:2026prc}. In passing, we also highlight that models with light vector mediators have been proposed to explain the observed $(g-2)_\mu$ anomaly~\cite{Foot:1994vd,Gninenko:2001hx, Murakami:2001cs, Ma:2001md} (for more recent works see Refs.~\cite{Greljo:2022dwn,Greljo:2021npi}).

In this class of models, the cross section for scattering involving neutrinos and fermions (e.g., in neutrino detection through ES) may be computed using the effective operator approach as long as the mass of the mediator is relatively large, compared to the typical momentum transfer of the process ($M_{Z'}^2 \gg Q^2$). Under this approximation, for flavor-conserving interactions one may compute the cross section using NSI, replacing  
\begin{equation}
    \label{eq:eps-lightZpr}
    \varepsilon^{f,V}_{\alpha\beta} \to \delta_{\alpha\beta} q_f q_{\nu_\alpha}\frac{1}{\sqrt{2} G_F}\left(\frac{g^\prime}{M_{Z'}}\right)^2 \, .
\end{equation} 
For example, a $B-3L_e$ model would yield charges $q_u=q_d=1/3$ (for all quark families), $q_e=q_{\nu_e} = -3$ and $q_\mu = q_\tau=q_{\nu_\mu}=q_{\nu_\tau}=0$. This means that, in the limit $M_{Z'}^2 \gg Q^2$, the corresponding cross section for ES is formally equivalent to the one obtained for NSI, setting $\varepsilon_{ee}^u = \varepsilon_{ee}^d = -1/9\, \varepsilon^e_{ee} $ and the rest of the NSI coefficients to zero. This allows to easily recast a given limit on NSI coefficients into a limit on the gauge coupling of the new interaction as a function of $M_{Z'}$. 

Neutrino oscillations in matter may also be affected by a $Z'$ mediator due to the new interactions it induces between neutrinos and matter fermions. Since such modifications arise from a coherent effect, the effects induced by light mediators is equivalent to that of NSI as long as their interaction length is shorter than the neutrino oscillation length, which for conventional neutrino oscillation experiments implies $M_{Z'}$ $\gtrsim 10^{-12}$~eV (see e.g. the discussion in Ref.~\cite{Gonzalez-Garcia:2006vic}). Moreover, since in forward coherent scattering the momentum transfer is negligible, the mapping in Eq.~\eqref{eq:eps-lightZpr} between NSI coefficients and $g^\prime/M_{Z'}$ can also be applied here. Finally, it is important to stress that if the charges of the new symmetry are the same for the different neutrino flavors (e.g., for a $B-L$ model) there will be no effect in oscillations; however the impact of the new interaction in the detection cross section of solar neutrinos may still be observable. 

\section{Impact of new interactions on the physics observables}
\label{sec:impact}

When considering BSM physics, it is important to note that the flavour basis, which diagonalises both NC and CC interactions, may not have this role in the presence of lepton-flavour violating interactions. In such cases, the scheme $N_{\rm ev} \propto \sum_\beta P_{e\beta} \sigma_\beta^{SM}$ is no longer valid and it is necessary to apply the density matrix formalism as discussed in Ref.~\cite{Coloma:2022umy}, leading to $N_{\rm ev} \propto \Tr  \left[ \rho^{(e)} \sigma \right]$, where $\sigma$ is a generalized cross section, not necessarily diagonal.

\subsection{Impact of NSI on the oscillation probabilities}

In presence of NC-NSI, the vacuum piece of the Hamiltonian is the same as in the SM,
\begin{equation}
    H_{\rm vac} = U_{\rm PDG} \begin{pmatrix}
0 & 0 & 0 \\
0 & \Delta_{21} & 0 \\
0 & 0 & \Delta_{31}
\end{pmatrix} U^{\dagger}_{\rm PDG},
\end{equation}
where $\Delta_{ij} \equiv  \Delta m^2_{ij}/2E_\nu$\, and $U_{\rm PDG}$ is the leptonic PMNS mixing matrix~\cite{Pontecorvo:1967fh, Maki:1962mu} defined using the conventional PDG parametrization~\cite{ParticleDataGroup:2020ssz}, see Eq.~\eqref{eq:PMNS}. However the matter potential felt by a neutrino at a given point $x$ along its trajectory gets modified as
\begin{equation}
V = \sqrt{2}\, G_F N_e(x)
\begin{pmatrix}
1 + \mathcal{E}_{ee}(x) & \mathcal{E}_{e\mu}(x)  & \mathcal{E}_{e\tau}(x)  \\
\mathcal{E}_{e\mu}^*(x) & \mathcal{E}_{\mu\mu}(x)  & \mathcal{E}_{\mu\tau}(x)  \\
\mathcal{E}_{e\tau}^*(x) & \mathcal{E}_{\mu\tau}^*(x)  & \mathcal{E}_{\tau\tau}(x) 
\end{pmatrix},
\end{equation}
where the ``1'' in the $ee$ entry of the matrix refers to the SM matter potential, and we have defined $\mathcal{E}_{\alpha\beta}(x) \equiv \sum_{f} Y_f(x) \varepsilon_{\alpha\beta}^{f,V}$ as the sum of all vector operators for fermions $f$ present in matter, properly reweighted according to the ratio of the fermion density $Y_f(x) \equiv N_f(x)/N_e(x)$. Note that for the MSW effect the NSI enter only through their purely vector combination, defined in Eq.~\eqref{eq:vecNSI}, since the axial-vector contribution exactly cancels. Moreover, neutrino oscillations are only sensitive to differences between the diagonal elements in the matrix, since we can always subtract a diagonal contribution to the Hamiltonian. We choose to remove $\mathcal{E}_{\mu\mu}$, which yields:
\begin{equation}
\label{eq:Hmat}
V = \sqrt{2}\, G_F N_e(x)
\begin{pmatrix}
1 + \tilde{\mathcal{E}}_{ee}(x) & \mathcal{E}_{e\mu}(x)  & \mathcal{E}_{e\tau}(x)  \\
\mathcal{E}_{e\mu}^*(x) & 0  & \mathcal{E}_{\mu\tau}(x)  \\
\mathcal{E}_{e\tau}^*(x) & \mathcal{E}_{\mu\tau}^*(x)  & \tilde{\mathcal{E}}_{\tau\tau}(x)  
\end{pmatrix},
\end{equation}
where $\tilde{\mathcal{E}}_{\alpha\alpha} \equiv \mathcal{E}_{\alpha\alpha} - \mathcal{E}_{\mu\mu}$.

At this point it is important to highlight that, within the energy range of interest for this work, the relevant degrees of freedom are nucleons and therefore the sum over different fermions in Eq.~\eqref{eq:Hmat} should be done over electrons, protons and neutrons $(f\equiv e,p,n)$. Nonetheless, a proper matching between the EFT with nucleons and quarks allows to obtain the relation between the two sets of Wilson coefficients (see for example the pedagogical discussion in Ref.~\cite{Breso-Pla:2023tnz}) as $ \varepsilon_{\alpha\beta}^p = 2\varepsilon_{\alpha\beta}^u + \varepsilon_{\alpha\beta}^d $ and $\varepsilon_{\alpha\beta}^n = \varepsilon_{\alpha\beta}^u + 2\varepsilon_{\alpha\beta}^d$. Thus, it is possible to write the matter potential in terms of the NSI operators involving quarks and electrons, as is commonly done in the literature.

Finally let us mention in passing that, in presence of neutrino NSI, neutrino oscillations are affected by the presence of an exact degeneracy (the so-called LMA-Dark~\cite{Miranda:2004nb}, or generalized neutrino mass ordering degeneracy~\cite{Coloma:2016gei, Gonzalez-Garcia:2011vlg, Bakhti:2014pva}). This stems from an \emph{exact} symmetry of the Hamiltonian, which can be realized in presence of new interactions through a simultaneous shift of the standard oscillation parameters and of the NSI parameters. While the degeneracy can be broken by oscillation data with sufficiently different fermion densities, it has been shown that this effect is rather mild and leaves it practically unaffected, even when combining all available oscillation data~\cite{Gonzalez-Garcia:2013usa, Esteban:2018ppq,Coloma:2023ixt}. Instead, the only efficient way to break this degeneracy is through the inclusion of scattering effects~\cite{Coloma:2016gei}. Since the focus of our work is to study oscillation constraints on the new interactions, with an emphasis on the interplay and synergies between solar and long-baseline neutrino data at future facilities, we will focus on the study of the LMA solution, bearing in mind that the LMA-Dark solution cannot be broken using oscillation data alone\footnote{For NSI with electrons, the inclusion of scattering effects in solar neutrino detection at both JUNO and DUNE would actually break this degeneracy. Nonetheless, given that the LMA-Dark solution with NSI with electrons is already rejected at high confidence level with current solar neutrino data~\cite{Coloma:2023ixt} it will not be considered here. }. 

\subsubsection{Long-baseline neutrino oscillations}
\label{sec:theo-lbl}

For long-baseline experiments, neutrino propagation takes place within the upper layers of the Earth and therefore it is a good approximation to take the matter density, as well as the relative fermion densities, as approximately constant. Assuming that the Earth matter is electrically neutral, the matter potential for DUNE-LBL will eventually depend on the combination
\begin{equation}
\label{eq:matter-nsi}
    \varepsilon^\oplus_{\alpha\beta} \equiv \varepsilon_{\alpha\beta}^{e,V} + \varepsilon_{\alpha\beta}^{p,V} + Y_n^\oplus \varepsilon^{n,V}_{\alpha\beta} = \varepsilon_{\alpha\beta}^{e,V} + (2 + Y_n^\oplus)\varepsilon_{\alpha\beta}^{u,V} + (1 + 2Y_n^\oplus) \varepsilon^{d,V}_{\alpha\beta} \, ,
\end{equation}
where $Y_n^\oplus \simeq 1.051$.

DUNE-LBL will collect data in the $\nu_\mu \to \nu_e, \bar\nu_\mu \to \bar\nu_e$ (appearance) and $\nu_\mu \to \nu_\mu, \bar\nu_\mu \to\bar\nu_\mu$ (disappearance) channels, which are sensitive to different subsets of NSI parameters. In particular, appearance probabilities are most sensitive to $\varepsilon_{e\mu}$ and $\varepsilon_{e\tau}$ since they directly modify the effective matter potential in the $e$-row/column of the Hamiltonian, which drives the resonance structure relevant for $\nu_\mu \rightarrow \nu_e$ transitions. Since the appearance probabilities are used to search for CP violation, it is not surprising that the inclusion of NSI effects in these channels leads to degenerate solutions involving the CP phase $\delta$. On the other hand, the disappearance probability is less sensitive to matter effects at leading order, but NSI can still play a role through a modification of the position/depth of the oscillation dip. The NSI parameter that has the largest impact on this channel is $\varepsilon_{\mu\tau}$; however important effects are also obtained from $\tilde\varepsilon_{\tau\tau}$. In this case, the presence of NSI in the $\mu-\tau$ sector leads to important degeneracies involving $\theta_{23}$, since its measurement is extracted from the position and size of the dip in the disappearance oscillation probability. 

The appearance of multiple degenerate solutions involving standard oscillation and NSI parameters has been widely studied in the literature. However, less attention has been paid to the existence of possible flat directions in the NSI parameter space, which would allow two (or more) NSI parameters to be nonzero simultaneously without significantly affecting the oscillation probabilities. In the context of DUNE-LBL, the most relevant of such flat directions involves the $\varepsilon_{ee}$ and $\varepsilon_{e\tau}$ parameters (see e.g. Refs.~\cite{Coloma:2015kiu, deGouvea:2015ndi}). Given that this flat direction is relevant for our analysis, we discuss it in some detail next. 

The origin of this flat direction can be traced back to the analytical expression of the Hamiltonian in matter. For simplicity, and since we take $\delta=0$ in our analysis, for this discussion let us assume a real PMNS matrix parametrized as $U = R_{23} R_{13} R_{12}$, where $R_{ij}$ refers to a real rotation in the $i-j$ sub-block. Defining $H$ as the Hamiltonian in the flavor basis, it is convenient to work on a basis where the 23 and 13 rotations have been carried out, so that $\hat H = R_{13}^\dagger R_{23}^\dagger H R_{23} R_{13}$. In the Earth, the SM matter potential in the hatted basis is simply:
\begin{equation}
\label{eq:VhatSM}
\hat V_{\rm SM} = 
 V_{\rm CC} \begin{pmatrix}
c_{13}^2 & 0 & c_{13} s_{13} \\
 0 & 0 & 0 \\
 c_{13} s_{13} & 0 & s_{13}^2 
\end{pmatrix} \, ,
\end{equation}
where $V_{\rm CC} \equiv \sqrt{2}G_F N_e^\oplus$ is approximately constant in the Earth. It is straightforward to obtain a similar expression in presence of NSI. For example, setting all NSI to zero except $\varepsilon_{ee}^\oplus$ and $\varepsilon_{e\tau}^\oplus$, and assuming only real NSI, the 1-3 and 3-1 entries get modified as:
\begin{equation}
c_{13} s_{13}  \to  c_{13} s_{13} \left(1 + \tilde\varepsilon^\oplus _{ee}\right) + c_{23} (c_{13}^2 - s_{13}^2) \varepsilon^\oplus _{e\tau} 
\label{eq:Vhat13}
\end{equation}
Thus, for any given $\tilde\varepsilon^\oplus_{ee}$ it is always possible to find a value of $\varepsilon^\oplus_{e\tau}$ that cancels the non-standard contribution and allows to recover the SM result for this entry:
\begin{equation}
\varepsilon^\oplus_{e\tau} = -\frac{c_{13} s_{13} }{c_{23} \left(c_{13}^2-s_{13}^2\right)} \tilde\varepsilon^\oplus_{ee} \simeq -0.22 \tilde\varepsilon^\oplus_{ee}  \, .
\end{equation}
For this value of $\varepsilon_{e\tau}^\oplus$, the full matter potential only depends on $\tilde\varepsilon_{ee}^\oplus$ and takes the form:
\begin{equation}
\hat V \simeq \hat V_{\rm SM} + 
V_{\rm CC} 
\begin{pmatrix} 
 1 + s_{13}^2   & t_{23} s_{13} & 0 \\
 t_{23} s_{13} & 0 & t_{23} s_{13}^2 \\
 0 & t_{23} s_{13}^2  & - s_{13}^2   
 \end{pmatrix}  \tilde\varepsilon^\oplus_{ee} \, ,
\end{equation}
where $t_{23}\equiv \tan\theta_{23}$ and we have expanded on $\theta_{13}$, keeping only terms up to second order in $s_{13}$, but we stress that no perturbative expansion has been carried out on the NSI parameters. We see that, for most entries, the impact of NSI is suppressed with $s_{13}$ or $s_{13}^2$. However, a large effect may be expected on the $\nu_\mu \to \nu_e$ appearance probabilities since the $1-1$ entry in the potential is not suppressed with $s_{13}$, which we discuss next.

As a starting point, let us work under the approximation $\Delta_{21} \to 0$, keeping only linear terms in $s_{13}$. As explained in more detail in App.~\ref{app:degeneracy}, under these approximations it is possible to derive an upper bound on the extra contribution to the oscillation amplitude due to NSI:
\begin{equation}
\left|\delta A_{\mu e} \right| \le s_{13}s_{23}\,\frac{\Delta_{31}}{\Delta_{31}-V_{\rm CC}}\left\{ r\,|\kappa|\left|r\left(e^{-i\phi_3}-1\right) - \frac{e^{-i\phi_m}-1}{1+\tilde\epsilon_{ee}}\right| + \frac{|\tilde\epsilon_{ee}|\,\phi_{m,0}^2}{2}\right\} \, . \label{eq:diff-upperbound}
\end{equation}
Here, $\phi_m$ and $\phi_3$ refer to the phases associated to the matter and vacuum amplitudes, defined as
\begin{equation}
\begin{split}
\phi_m = & (1 + \tilde\epsilon_{ee}) V_{\rm CC} L \equiv \phi_{m,0} (1 + \tilde\epsilon_{ee}) \, ,\\
\phi_3 = & \Delta_{31} L \, ,
\end{split}
\end{equation}
where $\phi_{m,0} \equiv V_{\rm CC} L$ is the matter phase in the SM. We have also defined $r$ and $\kappa$ as 
\begin{equation}
r\equiv \frac{\phi_{m,0}}{\phi_3} = \frac{V_{\rm CC}}{\Delta_{31}}\, ;  \qquad \kappa \equiv \frac{\tilde\epsilon_{ee}}{1-r(1+\tilde\epsilon_{ee})} \, .
\end{equation}
From Eq.~\eqref{eq:diff-upperbound} we see that the first term inside the brackets is proportional to $r$, which is small for DUNE ($r\simeq0.17$--$0.35$ for $E=2$--$4$~GeV). On the other hand, the second term arises from a cancellation in the evolution of the $\nu_e$-like matter eigenstate, as shown in  App.~\ref{app:degeneracy}: while its eigenvalue is $V_{\rm CC}(1+\tilde\epsilon_{ee})$, its mixing is inversely proportional to $(1 + \tilde\epsilon_{ee})$. Thus, as $\tilde\epsilon_{ee}$ grows also does the corresponding phase but, at the same time, this reduces the mixing of the eigenstate, which compensates the effect. The cancellation is not complete, though: what survives is the dephasing between the SM and NSI matter phases accumulated along the path, given by the last term in Eq.~\eqref{eq:diff-upperbound}. For DUNE, $\phi_{m,0} \simeq 0.7$ and therefore this remainder is  small, even for relatively large values of $\tilde\epsilon_{ee}$. 

\subsubsection{Solar neutrino oscillations}
\label{sec:solar-probs}

Flavor transitions for solar neutrinos in presence of NSI are affected in two main ways. First, the neutrino mixing angle at the production point inside the Sun may get modified due to the impact of NSI on the matter potential. Second, neutrinos arriving to the detector at night will suffer matter effects due to forward coherent scattering as they propagate through several layers of the Earth. This effect, usually referred to the \emph{day-night asymmetry}, is particularly relevant for relatively high energies ($E_\nu \geq 5$~MeV) and can also be modified by the new interactions. Moreover, as already mentioned, in presence of NSI affecting both detection and propagation it is not enough to use the transition probabilities, because the interference effects between the amplitudes in propagation and in detection need to be accounted for. In order to include these, we opt to use the density matrix formalism, as in Refs.~\cite{Coloma:2022umy, Coloma:2023ixt}. In our calculations we have included the day-night asymmetry following closely Ref.~\cite{Lisi:1997yc}, adapting the calculation to the density matrix formalism as we outline below. 

Let us start by defining the density operator $\rho^{(\gamma)}_{\alpha\beta} \equiv \mathcal{S}_{\alpha\gamma} \mathcal{S}_{\beta\gamma}^*$, where $\mathcal{S}$ is the evolution operator in the flavor basis. In absence of CC-NSI, only electron neutrinos are produced in the Sun and therefore we are particularly interested in computing $\rho^{(e)}_{\alpha\beta}$. 
For a neutrino traveling from the center of the Sun to a detector on Earth, the evolution operator can be computed taking into account the propagation in different steps, as 
\begin{equation}
    \mathcal{S} = \mathcal{S}_\oplus \mathcal{S}_{\rm vac} \mathcal{S}_\odot \, ,
\end{equation}
where $\mathcal{S}_\oplus$ and $\mathcal{S}_\odot$ refer to the evolution operator in the Earth and in the Sun, respectively, while $\mathcal{S}_{\rm vac}$ refers to the evolution in vacuum (that is, since the neutrino exits the Sun and until it arrives to the Earth's surface). An important observation here is to note that the density matrix may be rewritten as
\begin{align}
    \rho^{(e)}_{\alpha\beta} = \mathcal{S}_{\alpha e}\mathcal{S}_{\beta e}^* = & 
     \sum_{i,k} (\mathcal{S}_\oplus)_{\alpha i} (\mathcal{S}^*_\oplus)_{\beta k} 
    (\mathcal{S}_\mathrm{vac})_{ii} (\mathcal{S}^*_\mathrm{vac})_{kk}
    (\mathcal{S}_\odot)_{i e} (\mathcal{S}^*_\odot)_{ k e} = \\
    = & \sum_i (\mathcal{S}_\oplus)_{\alpha i} (\mathcal{S}^*_\oplus)_{\beta i}
    (\mathcal{S}_\odot)_{ i e} (\mathcal{S}^*_\odot)_{i e} \, ,
\end{align}
where we have used the fact that, for propagation in vacuum the evolution matrix is diagonal and the acquired phases between the Sun and the Earth average out, so we get $(\mathcal{S}_\mathrm{vac})_{ii} (\mathcal{S}^*_\mathrm{vac})_{kk} = \delta_{ik}$. We finally obtain 
\begin{equation}
\rho^{(e)}_{\alpha\beta} = \sum_i (\rho^{(i)}_\oplus)_{\alpha\beta} P_{ei}^\odot \, ,
\label{eq:rho-e}
\end{equation}
where we have substituted $P_{ei}^\odot \equiv (\mathcal{S_\odot})_{ie} (\mathcal{S_\odot}^*)_{ie}$ and we have defined the density matrix relevant for neutrino propagation inside the Earth as  
\begin{equation}
\label{eq:rho-earth}
    (\rho^{(i)}_\oplus )_{\alpha\beta} = (\mathcal{S}_\oplus)_{\alpha i} (\mathcal{S}_\oplus^*)_{\beta i} \, .
\end{equation}
Note that the density matrix in the Earth depends on the neutrino trajectory (since this determines the number of layers crossed before reaching the detector), which is fully defined by the nadir angle $\eta$. Thus, $\rho_\oplus = \rho_\oplus(\eta)$. 

From Eq.~\eqref{eq:rho-earth} we see that the propagation in the Sun and the Earth are effectively decoupled, which greatly simplifies the calculation of the two processes, discussed in detail below. 

\paragraph{Flavor transitions in the Sun} 

When computing the values of $P_{ei}^\odot$ we will assume fully adiabatic transitions. Although the presence of large enough NSI can lead to departures from the adiabatic regime (as discussed in Ref.~\cite{Coloma:2023ixt}) we will see that within the sensitivity regions of DUNE and JUNO we expect the flavor transitions to be adiabatic and therefore this approximation is adequate. We also highlight that the use of the adiabatic approximation implies that the transition probabilities inside the Sun will only depend on the fermion densities at the production point. 

\begin{figure}
\centering
\includegraphics[width=\textwidth]{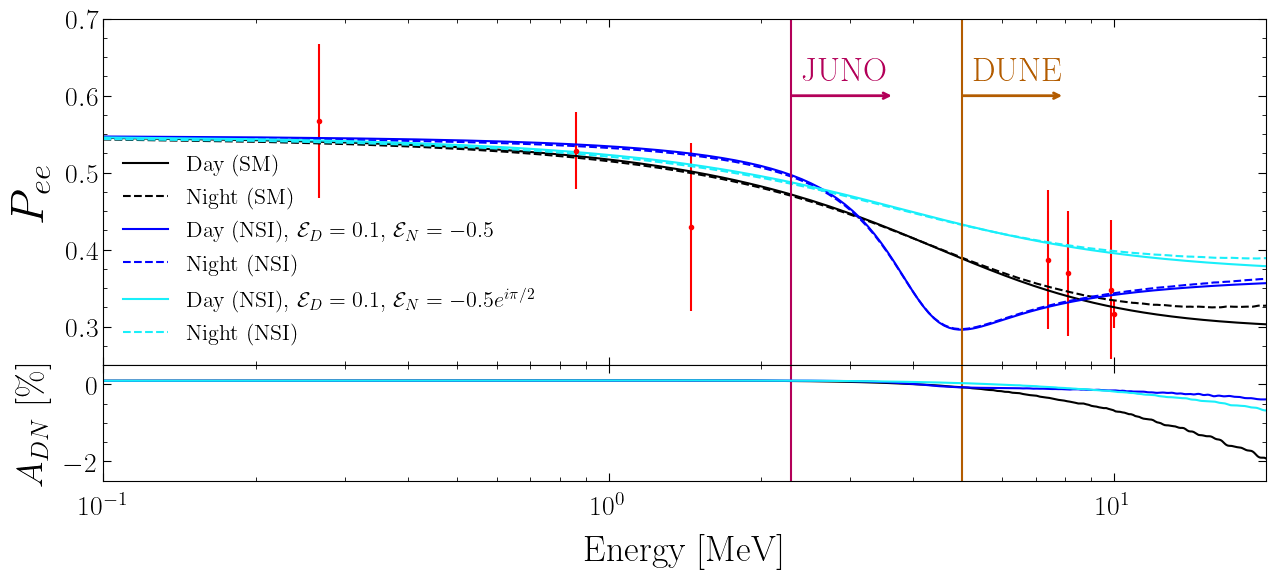}
\caption{Survival probability of electron neutrinos as a function of their energy. The SM prediction (black) is compared to the result in presence of NSI with electrons (cyan and blue). For the latter two $\abs{\varepsilon_N}$ is the same; however the cyan lines incorporate a complex phase, showing that we cannot restrict to real $\varepsilon_N$. Solid lines show the result without taking into account propagation through the Earth, while dashed lines show the result averaging over night exposure times. For illustration, red dots indicate the experimentally measured survival probabilities taken from Ref.~\cite{ParticleDataGroup:2020ssz}; the vertical colored lines indicate the energy thresholds assumed for the two experiments considered in our analysis. In the lower panel, we show the day/night asymmetry as a function of neutrino energy, for the same set of NSI parameters as in the upper panel.  Neutrinos are assumed to be produced at a point near the center of the Sun, where $N_e \approx 5.5 \times 10^{25}~\mathrm{cm^{-3}}$. As for the solar oscillation parameters, we take $\Delta m^2_{21} = 7.5 \times 10^{-5}~\rm{eV}^2$, and $\sin^2 \theta_{12} = 0.3092$. 
\label{fig:Pee}}
\end{figure}

In the Sun a two-family approximation is entirely valid as, for solar neutrino energies, the third neutrino mass eigenstate is effectively decoupled from the system. For our solar neutrino analysis, we perform a change of basis since this greatly simplifies the computation of the transition probabilities. Specifically, we define the leptonic mixing matrix as $U_{\rm PMNS} = OR_{12}$, where $O = U_{23} R_{13}$, $R_{ij}$ refers to a real rotation (orthogonal matrix)  in the $i-j$ sector, and $U_{ij}$ stands for a complex unitary matrix. Using this parametrization, we may write
\begin{equation}
    O = \begin{pmatrix}
        c_{13} & 0 & s_{13} \\
        -s_{13}s_{23}e^{i \delta} & c_{23} & c_{13}s_{23}e^{i \delta} \\
        -c_{23}s_{13} & -s_{23} e^{-i \delta} & c_{23}c_{13}
    \end{pmatrix} .
\end{equation}
In the rotated basis, the Hamiltonian is given by
\begin{equation}
    \hat{H} = O^{\dagger} H O = R_{12} H_{\rm vac} R^{\dagger}_{12} + O^{\dagger} V O .
\label{eq:Orot}
\end{equation}
Since the third neutrino decouples, we can focus on the $2 \times 2$ sub-block which governs the flavor transitions: 
\begin{equation} 
\label{eq:H2x2}
\hat{H}^{2\times 2} = \frac{\Delta_{21}}{2} \begin{pmatrix}
-\cos2\theta_{12} & \sin2\theta_{12} \\
\sin 2\theta_{12} & \cos2\theta_{12}
\end{pmatrix} 
+ 
V_{\rm CC}(x)
\begin{pmatrix}
c_{13}^2 - \mathcal{E}_D(x) & \mathcal{E}_N(x) \\
\mathcal{E}^*_N(x) & \mathcal{E}_D(x)
\end{pmatrix},
\end{equation}
where $\mathcal{E}_{N,D}(x) = \sum_f Y_f(x) \varepsilon^f_{N,D}$ are effective NSI parameters in the two-neutrino system, and $V_{\rm CC}(x) = \sqrt{2}G_F N_e(x)$ is the matter potential in the SM, which may depend on the position along the trajectory. The effective NSI parameters in two families are related to the NSI parameters in the $3\times 3$ flavor basis as
\begin{align}
        \varepsilon^f_N = & c_{13} c_{23} \varepsilon^{f,V}_{e\mu}  
            - c_{13}  s_{23} \varepsilon^{f,V}_{e\tau} e^{-i\delta}   
            + s_{13} e^{-i\delta} \left( s_{23}^2 \varepsilon^{f,V}_{\mu\tau}  e^{-i\delta}
                                              - c_{23}^2 \varepsilon^{f,V*}_{\mu\tau}  e^{i\delta} 
                                              + s_{23} c_{23} \tilde{\varepsilon}^{f,V}_{\tau\tau} 
           \right) \, , \label{eq:epsN} \\
    \varepsilon^f_D  = & - \frac{c_{13}^2}{2} \tilde{\varepsilon}^{f,V}_{ee}
        + \frac{\left(s_{23}^2 - c_{23}^2  s_{13}^2 \right)}{2} \tilde{\varepsilon}^{f,V}_{\tau\tau} + s_{13} c_{13} e^{i\delta}\left[ s_{23} \mathrm{Re}(\varepsilon^{f,V}_{e\mu}) 
        + c_{23} \mathrm{Re}(\varepsilon^{f,V}_{e\tau}e^{-i\delta}) \right] \nonumber \\
        &  - s_{23} c_{23} [ 1 + s_{13}^2 ]\,\mathrm{Re}(\varepsilon^{f,V}_{\mu\tau} e^{-i\delta}) \label{eq:epsD}
         \, , 
\end{align}
where $c_{ij} \equiv \cos\theta_{ij}, s_{ij} \equiv \sin\theta_{ij}$. The probabilities $P_{ei}^\odot$ are simply obtained as a function of the mixing angle at production, as:
\begin{align}
    P_{e1}^\odot & = c_{13}^2 \cos^2\theta_{\rm NSI}(x_0) \, ,\\
    P_{e2}^\odot & = c_{13}^2 \sin^2\theta_{\rm NSI}(x_0) \, ,\\
    P_{e3}^\odot & = s_{13}^2 \, , 
\end{align}
where $\theta_{\rm NSI}$ is the mixing angle in presence of NSI (which depends on the matter potential at the production point $x_0$). Its value is obtained upon diagonalization of the Hamiltonian in Eq.~\eqref{eq:H2x2}, as:
\begin{align}
    \left(\frac{\Delta m^2_{\rm NSI}}{4 E_\nu }\right)^2 & = \bigg|\frac{\Delta_{21} \sin2\theta_{12}}{2} + V_{\rm CC} \mathcal{E}_N \bigg|^2 + \left[ \frac{\Delta_{21}\cos2\theta_{12}}{2} - \frac{V_{\rm CC}}{2} \left(c_{13}^2 - 2\mathcal{E}_D \right) \right]^2 \, , \label{eq:Deltam_NSI} \\
    \cos 2\theta_{\rm NSI} & = \frac{ \Delta m^2_{21} \cos 2\theta_{12} - 2 E_\nu V_{\rm CC} (c_{13}^2 - 2 \mathcal{E}_D ) }{ \Delta m^2_{\rm NSI}} \, . \label{eq:thetaM}
\end{align}
where we stress that $V_{\rm CC}, \mathcal{E}_{N}$ and $\mathcal{E}_{D}$ all depend on $x_0$. Moreover, note that the mixing angle in matter depends on $|\Delta_{21}\sin 2\theta_{12}/2 + V_{\rm CC}\mathcal{E}_N|$ and, since $\mathcal{E}_N$ can be complex, its value will depend on the complex phase associated to this parameter. This renders the computation of the transition probabilities for solar neutrinos dependent on CP phases (contrary to the naive expectation for oscillations in two families), as shown in Fig.~\ref{fig:Pee}. 

Let us also highlight that, given our unconventional parametrization of the leptonic mixing matrix, some care must be put when comparing our results to other works in the literature. In particular, we highlight that our choice allows to identify the vacuum mixing parameters (including $\delta$) with those employed in the conventional parametrization of the PMNS (where the CP-violating phase is associated to the 1-3 rotation). Nonetheless, the equivalence does not hold for some of the non-standard CP phases, which get shifted by $\delta$ (see App.~\ref{app:Omat} for details). For the same reason, we obtain slightly different expressions in Eqs.~\eqref{eq:epsN} and \eqref{eq:epsD} with respect to those in Refs.~\cite{Esteban:2018ppq, Coloma:2023ixt}. In any case our results will be presented using the conventional parametrization for the NSI parameters, fully defined by Eqs.~\eqref{eq:Hmat} and \eqref{eq:PMNS}. Moreover, we focus on CP-conserving NSI in order to reduce the dimensionality of the problem, making it more tractable from the computational point of view. However we do allow the off-diagonal NSI parameters to take both positive and negative real values, which is equivalent to including $\phi_{\alpha\beta}=0,\pi$ in our fits. 

\paragraph{Propagation through the Earth} 

As for the neutrino propagation inside the Earth, the evolution of the neutrino system can be computed in two families, since for solar neutrino energies the third neutrino mass eigenstate is effectively decoupled. We consider the Earth to be formed by 19 layers with constant matter densities, set according to the Preliminary Reference Earth Model (PREM)~\cite{Dziewonski:1981xy} profile. For a given neutrino trajectory (determined by a nadir angle $\eta$), the number of layers crossed and the distance traveled within each layer is computed from simple geometrical considerations taking into account the latitude of the detector, as in Ref.~\cite{Lisi:1997yc}. The propagation is carried out layer by layer: at the beginning of each layer the system is diagonalized using Eq.~\eqref{eq:thetaM}; the propagation in the diagonal basis is done assuming the matter density is constant within the layer; and, finally, at the end of the layer we switch back to the flavor basis (see App.~\ref{app:DN} for details). The full evolution operator is obtained as the product of the individual evolution operators for all layers crossed along the trajectory. Once the density matrix in the Earth has been computed for a given nadir angle the result needs to be properly reweighted since, for a detector located at a given latitude, the accumulated exposure through the year will be higher for certain nadir angles. This is again implemented following Ref.~\cite{Lisi:1997yc}. 

The comparison of the transition probabilities obtained for neutrinos arriving during the night ($P_N$) or during the day ($P_D$) allows to define the so-called day-night asymmetry, as 
\begin{equation}
    A_{D/N} = \frac{1}{2}\frac{P_D -P_N}{P_D + P_N}\, ,
\end{equation}
where $P_N$ includes an integral over all nadir angles corresponding to neutrinos arriving at night (for $P_D$ the corresponding integral over $\eta$ is trivial since those trajectories do not cross the Earth). The size of the day-night asymmetry is shown in the lower panel in Fig.~\ref{fig:Pee} as a function of the energy, for the SM (black) and for two choices of NSI parameters (light and dark blue lines). As can be seen, NSI can lead to an important reduction of the asymmetry at high energies. This shows the relevance of a proper computation of the day/night asymmetry in order to determine the sensitivity to NSI using solar neutrinos.

\subsection{Impact of NSI on the detection cross section of solar neutrinos}
\label{sec:detection}

At DUNE and JUNO, solar neutrinos interact through three different types of cross sections: CC cross sections with nuclei, NC cross sections with nuclei, and neutrino-electron elastic scattering (ES). 

Upon inclusion of new NC-like interactions between quarks and neutrinos, their corresponding interaction cross section with the detector material may also be affected. A priori, such effects should also be included in the analysis in a consistent manner, and may carry complementary information and/or sensitivity to new operators (for recent works in this direction, see Refs.~\cite{Abbaslu:2025fwt, Abbaslu:2023vqk, Gehrlein:2026ier}). For DUNE-LBL we follow the analysis of the collaboration which focuses on CC interactions, and the NC contribution to the event sample is subleading. In the case of solar neutrinos, we do not consider the impact of BSM physics on NC scattering with nuclei since the cross section is much smaller than the corresponding CC/ES cross sections and, moreover, it is subject to large uncertainties (see e.g. the detailed discussion in Ref.~\cite{Meighen-Berger:2024xbx}). A detailed study of the added value from the combination of CC/ES data with a NC sample falls outside the scope of the current work and is left for future studies.

The inclusion of new interactions may also affect neutrino-electron scattering rates in the detection of solar neutrinos, a process that is relevant for both DUNE and JUNO. Particularly for NSI, the cross section gets modified as~\cite{Coloma:2022umy} 
\begin{equation}
\begin{aligned}
\label{eq:xsec-ES}
\frac{d\sigma^{\text{ES, NSI}}}{dT_e}(E_\nu, T_e) = \frac{2G_F^2 m_e}{\pi} \left[ {C^2_{L}} + C_{R}^2  (1 - y)^2 - \{ C_{L} , C_{R} \} \frac{m_e y}{2E_\nu} \right] ,
\end{aligned}
\end{equation}
where $m_e$ is the electron mass, $T_e$ is its recoil energy, $E_\nu$ is the neutrino energy, and $y$ is defined as $y \equiv T_e/E_\nu$. The above cross section follows the same expression as in the SM, noting that the couplings have been promoted to $3 \times 3$ hermitian matrices. As these are affected by the new interactions, they may have a non-standard flavor structure 
\begin{equation}
\begin{aligned}
    C^{L}_{\alpha \beta} &= c_{L \beta} \delta_{\alpha \beta} + \varepsilon^{e,L}_{\alpha \beta} , \quad C^{R}_{\alpha \beta} =c_{R \beta} \delta_{\alpha \beta} + \varepsilon^{e,R}_{\alpha \beta} ,
\end{aligned}
\end{equation}
where the SM couplings $c_{L,R \, \beta}$ are defined in terms of the weak mixing angle $\theta_W$, as
\begin{equation}
\begin{aligned}
    c_{Le} &= \sin^2\theta_W + \frac{1}{2}, \: \: c_{Re} = \sin^2\theta_W , \\ 
    c_{L\mu} = c_{L\tau} &= \sin^2\theta_W - \frac{1}{2}, \: \: c_{R\mu} = c_{R\tau} = \sin^2\theta_W .
\end{aligned}
\end{equation}
Of course, when $\varepsilon^{e,X}_{\alpha \beta}$ are set to zero, we recover the expressions of the SM. Also, we stress that radiative corrections are ignored here for simplicity.

\section{Simulation details}
\label{sec:simulation} 
We present a publicly available code which was used to simulate the expected number of solar neutrino events and compute
the corresponding $\chi^2$ values for DUNE and JUNO in presence of NSI\footnote{The code is available at \url{https://github.com/Alberto-S-V/Solar_neutrinos_in_DUNE_and_JUNO}.}. 

\subsection{Long-Baseline neutrino oscillations at DUNE}
The results for DUNE-LBL have been obtained using the GLoBES libraries~\cite{Huber:2004ka, Huber:2007ji}. Specifically, we use the public DUNE AEDL files provided with Ref.~\cite{DUNE:2021cuw}. These provide results that approximately match the sensitivities in the DUNE-TDR~\cite{DUNE:2020ypp} and include correlated systematic uncertainties among different signal and background contributions (which uses the framework developed for Ref.~\cite{Coloma:2012ji}). In order to modify the oscillation probabilities to include NSI effects in propagation, we use the MonteCUBES~\cite{Blennow:2009pk} plug-in for NSI.

The total exposure considered for DUNE-LBL is 300~\ktMWyr. The beam configuration used corresponds to 80~GeV protons (the so-called ``Optimized'' configuration), and the data taking time is split equally between the two horn focusing modes, following Ref.~\cite{DUNE:2020ypp}. The total data taking time required to achieve the assumed 300~\ktMWyr exposure will ultimately depend on the timescale of the required beam upgrades for Phase II, as well as on the availability of the four detector modules. Assuming that the third and fourth detector modules are installed during the fourth and sixth year of operation, and that the beam power is upgraded to 2.4~MW during the sixth year, a total of 7-8 years of operation will be required to reach the considered exposure. These assumptions are in line with the staged approach discussed in Ref.~\cite{DUNE:2022aul}. 

In presence of real NSI, the total number of parameters that enter the oscillation probabilities relevant for DUNE-LBL becomes rather large: 6 standard oscillation parameters, plus 5 real NSI coefficients: $\tilde\varepsilon_{ee}^\oplus, \tilde\varepsilon_{\tau\tau}^\oplus, \varepsilon_{e\mu}, \varepsilon_{e\tau}, \varepsilon_{\mu\tau}$. The parameter space is scanned with MultiNest~\cite{Feroz:2008xx, Feroz:2013hea}, which has shown a very good performance for multi-dimensional problems in many problems in particle physics, even in presence of degenerate solutions (see e.g. Ref.~\cite{Martinez:2017lzg}). Nonetheless, while MultiNest is used here as an efficient tool to scan the parameter space, our results will be presented following a frequentist approach (in other words, we will show the regions corresponding to a $\Delta\chi^2$ below a given threshold). 

\subsection{Solar neutrinos}

Throughout this work, for solar neutrinos we will consider 200~\ktyr of exposure for both DUNE and JUNO. For JUNO, this corresponds to 10 years of data taking. For DUNE it will ultimately depend on the timescale when the four modules will be available. According to Ref.~\cite{DUNE:2022aul}, the first two modules of the far detector will be available during Phase I and therefore our assumed exposure of 200~\ktyr would require 10 years of operation. If Phase II is approved, the third and fourth modules will be available during the fourth and sixth year of operation, which would consequently reduce the total data taking period to 7-8 years.

\begin{figure}[htb!]
\centering
    \includegraphics[width=1\textwidth]{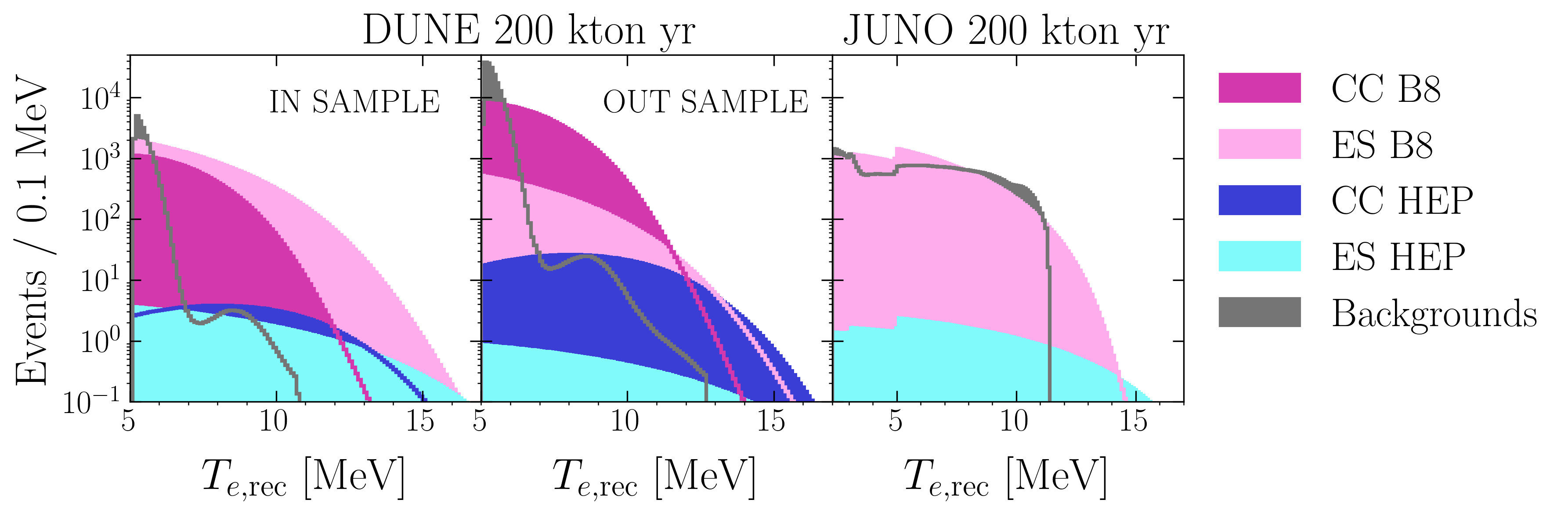}
\caption{Number of simulated signal events (colored histograms) and background (shaded histograms) as a function of the reconstructed electron recoil energy, in bins of $0.1$~MeV, for DUNE (left and middle panels for the IN/OUT samples, respectively) and JUNO (right panel). Energy resolution effects and detection efficiencies are already included. Results are shown for standard interactions, with $\Delta m^2_{21} = 7.5 \times 10^{-5}~\rm{eV}^2$ and $\sin^2 \theta_{12} = 0.3092$. 
\label{fig:events}}
\end{figure}

Figure~\ref{fig:events} shows the number of ES signal events per bin after selection efficiencies and reconstruction effects, for DUNE (divided into IN/OUT samples, defined in Sec.~\ref{sec:ES}) and for JUNO, showing excellent agreement with Refs.~\cite{Capozzi:2018dat,JUNO:2020hqc}. The total number of signal and background events is summarized in Tab.~\ref{tab:DUNE_JUNO_events}. The rest of this section summarizes the relevant details for the calculation of the signal events for ES and CC interactions. A summary of the main backgrounds included for each experiment is also presented for completeness. 

\begin{table}[htb!]
\centering
\begin{tabular}{llcc}
\toprule
 &  & DUNE (200 \ktyr) & JUNO (200 \ktyr) \\
\midrule
\multirow{2}{*}{ES signal}
& \ce{^8B} & 78674  & 68392 \\
& hep   & 247  & 172 \\
\midrule
\multirow{2}{*}{CC signal}
& \ce{^8B} & 243230 & -  \\
& hep   &  2004 & - \\
\bottomrule
Total background
&    & 212031 & 56644 \\
\bottomrule
\end{tabular}
\caption{Number of simulated events above threshold (after efficiencies), assuming $\Delta m^2_{12} = 7.5 \times 10^{-5}~\rm{eV}^2$, $\sin^2 \theta_{12}= 0.3092$. Signal events are shown separately for ES and CC interactions of \ce{^8B} and hep neutrinos. The total number of background events has been taken from Ref.~\cite{Capozzi:2018dat} and Ref.~\cite{JUNO:2020hqc} for DUNE and JUNO, respectively: for JUNO, these include the fiducial volume reduction, while for DUNE we sum the backgrounds for the IN/OUT samples.  }
\label{tab:DUNE_JUNO_events}
\end{table}

\subsubsection{Elastic scattering on electrons}
\label{sec:ES}

For a given neutrino trajectory, parametrized by $\eta$, the differential event rates (as a function of true electron recoil, $T_e$) can be computed as 
\begin{equation}
\label{eq:dNdTe}
    \frac{dN^{\rm ES} (\eta)}{dT_e}=N_t \Delta t \, W(\eta) \sum_k \int_{E_\nu^{min}}^{\infty} \frac{d \phi_k}{d E_\nu}  \, \mathrm{Tr}  \left\{ \rho^{(e)} (\eta) \frac{d\sigma}{dT_e}(E_\nu, T_e) \right\}dE_\nu,
\end{equation}
where $N_t$ stands for the number of targets (electrons) in the detector, $\Delta t$ for the exposure time, $\phi_k$ stands for the solar neutrino flux of a given component ($k= \left\{^8\mathrm{B}, \mathrm{hep}\right\}$ in this analysis), while the density matrix and the generalized cross section are given by Eqs.~\eqref{eq:rho-e} and~\eqref{eq:xsec-ES}, respectively. The weight function $W^\varphi(\eta)$ (with integral normalized to 1) is included to take into account that, throughout a calendar year, some trajectories are more likely than others depending on the latitude of the detector $\varphi$ (see Ref.~\cite{Lisi:1997yc} for details). As for the solar neutrino fluxes, we use the Standard Solar Model (SSM)~\cite{Bahcall:2004pz} with high metallicity~\cite{Grevesse:1998bj} (GS98), favored by\footnote{This conclusion is based on the expected number of events with standard interactions only. It remains unclear whether the inclusion of new physics effects could affect this preference.} recent measurements of CNO neutrinos by Borexino~\cite{BOREXINO:2020aww, BOREXINO:2023ygs}. Equation~\ref{eq:dNdTe} holds for both JUNO and DUNE. 

Next, we need to include the effects stemming from the finite resolution of the detector and the detection efficiencies. The differential event distribution as a function of the reconstructed electron recoil $T_{e, \mathrm{rec}}$ reads 
\begin{equation}
\label{eq:dNdTe_rec}
    \frac{dN^{\rm ES} (\eta)}{dT_{e, \mathrm{rec}}} = \epsilon_{\rm eff}(T_{e, \mathrm{rec}})\int dT_e  \mathcal{R}(T_e, T_{e, \mathrm{rec}}) \frac{dN^{\rm ES} (\eta)}{dT_e} \, , 
\end{equation}
where $\epsilon_\mathrm{eff}$ stands for the detection efficiency while $\mathcal{R}(T_e, T_{e, \mathrm{rec}})$ is a gaussian energy smearing function that depends on the electron recoil energy. For DUNE and JUNO we use~\cite{JUNO:2024fdc,Capozzi:2018dat} 
\begin{align}
\sigma_\mathrm{res}^\mathrm{DUNE}(T_e) & = 0.07\, T_e \, , \\
\sigma_\mathrm{res}^\mathrm{JUNO}(T_e) & = T_e \sqrt{ \left(\frac{a }{ \sqrt{T_e/\mathrm{MeV}}}\right)^2 + b^2 + \left(\frac{c}{T_e/\mathrm{MeV}} \right)^2} \, ,
\end{align}
with $a=2.614\%,~b=0.640\%$ and $c=1.205\%$ (see Tab.~5 in Ref.~\cite{JUNO:2024fdc}). As for $\eta$, we take sufficiently large bins so that smearing effects can be neglected, and therefore no smearing function in $\eta$ is included in Eq.~\eqref{eq:dNdTe_rec}. 
The final observable is the number of events per bin, which is obtained integrating Eq.~\eqref{eq:dNdTe_rec} in $\eta$ and $T_e$ using equally spaced bins in $\cos\eta \in [-1, 1]$ and $T_{e, \mathrm{rec}} \in [T_{\mathrm{thres}}, 20~\mathrm{MeV}]$, where $T_\mathrm{thres}$ is the lower energy threshold of the detector. The width of the bins used, as well as the detection thresholds for DUNE and JUNO\footnote{For JUNO, we use $T_\mathrm{thres} = 2.3~\rm{MeV}$ (as in  Ref.~\cite{Nairat:2025sju}) which is slightly more conservative than the 2.0~MeV threshold used by the collaboration~\cite{JUNO:2020hqc}.}, are summarized in Tab.~\ref{tab:det-params}.   
\begin{table}[htb!]
    \centering
    \begin{tabular}{c|c c}
    \hline
                    & DUNE & JUNO \\ 
                    \hline\hline
    Detector latitude $\varphi~[^\circ]$       & $44.4$ & $ 22$ \\
    Exposure [kton yr]      & 200 & 200 \\
    $\Delta t$  [yr]    &   7-8 & 10 \\
    $\sigma_{\rm res}/T_e$ at $T_e=1~\mathrm{MeV}$  & 7\%   & 2.95\%   \\
    $T_{\rm thres}$ [MeV] & $5$ & $2.3$  \\ 
    $\Delta T_{e}$ [MeV] & 0.5-1  & 0.1   \\ 
    $\Delta (\cos\eta)$ & 0.2 & 0.2  \\ 
                    \hline\hline
    \end{tabular}
    \caption{Main detector parameters used in our solar neutrino simulations, see text for details. For DUNE we consider a staged increase of the detector fiducial mass following Ref.~\cite{DUNE:2022aul}, which implies that 7-8 years of operation are required to achieve a total exposure of 200~kton-yrs. For JUNO we assume 20~kton fiducial mass and 10 years of data taking, corresponding to the same total exposure. }
    \label{tab:det-params}
\end{table}

In the case of DUNE, the simulated solar neutrino data is further divided into two event samples according to the maximum opening angle of the electron produced with respect to the direction of the Sun, defined by a forward cone of half-angle $40^\circ$ as in Ref.~\cite{Capozzi:2018dat}. This allows to obtain a statistical separation between ES events and CC events, which tend to produce electrons inside (IN) and outside (OUT) the cone, respectively. For ES events at DUNE, for each of the IN/OUT samples we apply constant selection efficiencies according to Ref.~\cite{Capozzi:2018dat}, as
\begin{equation}
    \epsilon_{\rm eff, IN}^{\rm DUNE, ES} = 0.81 ; \quad 
    \epsilon_{\rm eff, OUT}^{\rm DUNE, ES} = 0.19\, . 
\end{equation}
For JUNO, the assumed detection efficiency depends on the reconstructed energy, and it also includes a reduction in the initial fiducial volume ($20$~kton), following Ref.~\cite{JUNO:2020hqc}. After including both effects:  
\begin{equation}
\label{eq:JUNO-eff}
\epsilon_{\mathrm{eff}}^{\mathrm{JUNO}}(T_{e,\mathrm{rec}}) =
\begin{cases}
0.20145 & \text{if } {T_{e,\mathrm{rec}}} < 3~{\mathrm{MeV}},\\[6pt]
0.2501  & \text{if } 3~{\mathrm{MeV}} < {T_{e,\mathrm{rec}}} < 5~{\mathrm{MeV}}, \\[6 pt]
0.4212  & \text{if } {T_{e,\mathrm{rec}}} > 5~{\mathrm{MeV}}.
\end{cases}
\end{equation}

\subsubsection{Charged-current scattering on Argon}
\label{sec:CC}

DUNE will be capable of measuring CC interactions of the type 
$\nu_e + \ce{^{40}Ar} \rightarrow e^- + \ce{^{40}K^* }$, which includes $15$ different nuclear transitions from the Argon ground state to several Potassium excited states (denoted collectively by $\ce{^{40}K^* }$). The differential number of CC events, similarly to the ES events, is given by
\begin{equation}
\label{eq:dNdTe_CC}
    \frac{dN^{\rm CC} (\eta)}{dT_e}=N_t \Delta t \, W(\eta)\, \sum_i \sum_k  \int_{0}^{\infty} \frac{d\phi_k}{d E_\nu}  \rho^{(e)}_{ee} (E_\nu, \eta) \frac{d\sigma^{\text{CC, i}}}{dT_e}(E_\nu, T_e) dE_\nu,
\end{equation}
where the number of targets is the number of argon nuclei, and $\sigma^{\text{CC, i}}$ stands for the CC cross section for the $i$-th transition. Note that, in this case the trace selects only the $ee$ component in the density matrix (since we are assuming the CC interaction to be diagonal in flavor). 

To get the corresponding binned event rates, one should include the same Gaussian smearing function as for ES events (given that the observable signal is also an electron recoil in this case) and integrate over true recoil energies, as we did before. However we note that, for a given neutrino energy, the electron recoil for each nuclear transition is fixed so we can write
\begin{equation}
   \frac{d\sigma^{\text{CC, i}} (E_\nu, T_e)}{dT_e} =  \sigma^{\text{CC, i}} (E_\nu, T_e^i(E_\nu)) \delta [T_e - T_e^i(E_\nu)] \, .
\end{equation}
Upon insertion into the differential event rate, this allows to remove the integral in $T_e$. After applying smearing and efficiencies, the differential distribution as a function of reconstructed electron recoil reads:
\begin{equation}
    \label{eq:dNdTerec_CC}
    \frac{dN^{\rm CC} (\eta)}{dT_{e, \rm{rec}}} = N_t \Delta t \, W(\eta)\, \epsilon_{\rm eff}(T_{e, \rm{rec}}) \sum_{i, k}  \int_{0}^{\infty} \frac{d\phi_k}{d E_\nu}  P_{ee} (E_\nu, \eta) \, \mathcal{R}(T_e^i, T_{e, \rm{rec}}) \, \sigma^{\text{CC, i}}(E_\nu, T_e^i) \, dE_\nu \, ,
\end{equation}
where it should be kept in mind that $T_e^i = T_e^i(E_\nu)$. As for ES events, we use separate (and constant) selection efficiencies for the CC events within the IN/OUT regions, following Ref.~\cite{Capozzi:2018dat}: 
\begin{equation}
    \epsilon_{\rm eff, IN}^{\rm DUNE, CC} = 0.12 ; \quad 
    \epsilon_{\rm eff, OUT}^{\rm DUNE, CC} = 0.88\, . 
\end{equation}

Specific expressions for the CC cross section for the different nuclear transitions and the corresponding values of $\Delta E_i$ can be found in Ref.~\cite{Bhattacharya:2009zz} (see also Refs.~\cite{Capozzi:2018dat, Hajjar:2026oka}) and are summarized in App.~\ref{app:CCxsec} for convenience. 

\subsubsection{Backgrounds}

Our implementation of backgrounds for the solar analysis follows closely Appendix B in Ref.~\cite{Capozzi:2018dat} and Ref.~\cite{Nairat:2025qxd} for DUNE and JUNO, respectively. Here we just summarize the most relevant details for completeness. Albeit the specific details will be dependent on the detector technology, the most relevant backgrounds can be classified into three main categories, discussed in more detail below.

The first background contribution comes from interactions of cosmic rays leading to muon spallation inside the detector. In the case of DUNE, this background is heavily suppressed thanks to its remarkable depth and is generally subdominant, being only relevant below 10~MeV. We implement it following Ref.~\cite{Capozzi:2018dat} (see also Ref.~\cite{Zhu:2018rwc}). Conversely, this background is particularly severe for JUNO, given its much shallower depth when compared to other neutrino experiments. We implement this contribution following Ref.~\cite{Nairat:2025sju}, where it is argued that the normalization of the muon flux has been underestimated in previous studies. The same reference also proposes new background-rejection techniques capable of cutting the deadtime at JUNO by a factor of five, thanks to a considerable improvement on the muon-veto strategy. However we conservatively do not include it in our results. 

Additional backgrounds arise from radioactive decays of isotopes present in the detector (intrinsic radioactivity) and surrounding rock (external radioactivity). For DUNE, intrinsic radioactivity would lead to neutron capture on Ar. However this can be neglected in DUNE for energies higher than $5$~MeV, specially if the energy resolution is good (at the 7\%)~\cite{Parsa:2022mnj}. Conversely, neutrons originating in the surrounding rock would constitute the most relevant (and potentially harmful) background to the solar neutrino analysis. A passive shielding of 40~cm is assumed to decrease neutron capture backgrounds, in line with the assumptions in Refs.~\cite{Capozzi:2018dat, Parsa:2022mnj}. For JUNO, the contribution from external radioactivity can be made negligible through energy-dependent fiducial-volume cuts, which we also implement here (see Eq.~\eqref{eq:JUNO-eff}, and Ref.~\cite{JUNO:2020hqc}). Internal radioactivity is primarily associated with residual impurities in the liquid scintillator, with isotopes belonging to the \ce{^{238}U} and \ce{^{232}Th} decay chains providing the most important contribution, particularly in the recoil electron energy range of (2\text{--}3) MeV. To suppress radioactive backgrounds, Ref.~\cite{JUNO:2020hqc} proposes a recoil electron energy threshold of 2 MeV. In this work, we adopt instead the more conservative threshold of 2.3 MeV used in Ref.~\cite{Nairat:2025sju}. 

Finally, a third type of background comes from neutrino NC or CC interactions inside the detector that can mimic an ES event from solar neutrinos. At DUNE, CC interactions of solar neutrinos can only be partially distinguished from ES events: since both types of events carry information about NSI we treat them as a signal (see Sec.~\ref{sec:CC}). A priori, solar neutrinos could also lead to NC scattering with Ar nuclei. This is included in our calculation following Ref.~\cite{Capozzi:2018dat}. However, NC interactions with Ar proceed via an axial-vector operator so they are unaffected by vector NSI; hence we consider these events as a background since they are subleading (see also Ref.~\cite{Meighen-Berger:2024xbx}). For JUNO, inverse beta-decay from reactor antineutrinos may mimic an ES event; nonetheless, these can be efficiently rejected through the correlation of positrons and neutrons. Elastic scattering of reactor antineutrinos, on the other hand, would be an irreducible background: nonetheless this contribution is completely subleading~\cite{JUNO:2020hqc} and therefore neglected here.

\section{$\mathbf{\chi^2}$ definition}
\label{sec:chi2}

As outlined in Sec.~\ref{sec:simulation}, in this work DUNE-LBL is simulated using the public AEDL files provided by the collaboration in Ref.~\cite{DUNE:2021cuw}. Here we briefly summarize the $\chi^2$ implementation for completeness, while we refer the interested reader to Refs.~\cite{DUNE:2020ypp,DUNE:2021cuw} for details. Specifically, the DUNE-LBL $\chi^2$ includes four different simulated samples: $\nu_e$ appearance, $\bar\nu_e$ appearance, $\nu_\mu$ disappearance, and $\bar\nu_\mu$ disappearance:
\begin{align}
    \chi^2_\mathrm{DUNE-LBL}(\Theta, \varepsilon_{\alpha\beta}) = \mathrm{min}_{\xi_r} & \left\{  \chi^2_{\rm{app}, \nu_e} (\Theta, \xi_r, \varepsilon_{\alpha\beta}) + \chi^2_{\rm{app}, \bar\nu_e} (\Theta, \xi_r, \varepsilon_{\alpha\beta}) \nonumber \right. \\ 
    & \left.  + \chi^2_{\rm{dis},\nu_\mu} (\Theta, \xi_r, \varepsilon_{\alpha\beta}) + \chi^2_{\rm{dis}, \bar\nu_\mu} (\Theta, \xi_r, \varepsilon_{\alpha\beta}) 
    \right\} \, ,
\label{eq:chi2-LBL}
\end{align}
where $\Theta$ and $\xi_r$ refer to the oscillation and nuisance parameters, respectively, and each term includes both signal and background contributions to each sample. 
The GLoBES implementation used for the DUNE-TDR includes 9 different (correlated) sources of systematic uncertainties, as well as energy-dependent efficiencies for signal and background contributions to each sample. It is important to note that, while a near detector was explicitly simulated in Ref.~\cite{DUNE:2020ypp} to constrain the systematic uncertainties affecting the far detector measurement, in the AEDL files the near detector is not implemented. Instead, the systematic uncertainties assumed already take into account the impact of the near detector\footnote{We highlight that the assumed systematic uncertainties rely on the availability of the full suite of near detectors, included as part of DUNE Phase II; most likely, DUNE-Phase I would be subject to larger values~\cite{DUNE:2022aul}.}, as explained in Ref.~\cite{DUNE:2021cuw}. 

For our simulation of each solar neutrino experiment, a binned $\chi^2$ function is also defined as 
\begin{equation}
    \chi^2_\mathrm{solar} \left( \Theta, \varepsilon_{\alpha \beta} \right) = 
    \mathrm{min}_{\xi_r} \sum_s \sum_{i, j} \left( \frac{N^{\rm pred, s}_{ij} \left( \Theta, \xi_r, \varepsilon_{\alpha \beta} \right) - N^{\rm true, s}_{ij}}{\sqrt{N^{\rm true, s}_{ij}} }\right)^2 + \sum_r \left( \frac{\xi_r}{\sigma_r} \right)^2 \, , 
\label{eq:chi2-solar}
\end{equation}
where $i, j$ refer to the bin index in energy and zenith angle, respectively, while $s$ refers to the data sample ($s=\mathrm{IN/OUT}$ for DUNE, while $s=\mathrm{ES}$ for JUNO). Here, $N^{\rm true, s}_{ij}$ refers to the expected event rates that will be observed at the experiment (that is, the simulated ``true data'') while $N^{\rm pred, s}_{ij}$ refers to the predicted event rates for a given set of test values for the oscillation and NSI parameters, which may be affected by a set of the nuisance parameters $\xi_r$ (note that both the ``true'' and ``predicted'' event rates include signal and background contributions). For each nuisance parameter, a gaussian penalty term is added to the $\chi^2$ and the final result is obtained after minimization over the nuisance parameters, as indicated in Eq.~\eqref{eq:chi2-solar}. Specifically, we include nuisance parameters on: 
\begin{description}
    \item[Solar fluxes:] we include an overall $8 \%$ normalization error on the measurement of the $\ce{^8B}$ flux, as extracted from the NC measurement by the SNO collaboration~\cite{SNO:2003bmh}. We take this value instead of the strongest $4\%$ constraint usually employed in the literature, since the latter is based on ES measurements, which would be affected by the presence of vector NSI. In the case of the hep flux, we conservatively take a $16 \%$ relative error based on theoretical estimates (see Table 15 in Ref.~\cite{Bahcall:2005va}). 
    \item[Backgrounds:] we take an overall normalization uncertainty for both experiments at the 5\% level. In the case of DUNE, we take this uncertainty as fully correlated between the IN/OUT event samples.
    \item[Cross section:] the normalization of the solar neutrino CC events at DUNE is expected to be affected by the uncertainties on its corresponding cross section. Theoretical calculations differ considerably, with discrepancies as large as 10\% (see the discussion in Refs.~\cite{Capozzi:2018dat,Gardiner:2026psy} and references therein). Given that the CC cross section includes contributions from 15 different transitions, all of them with a different threshold, these could result into an overall normalization uncertainty as well as a shape uncertainty at low energies. We expect the shape uncertainties to cancel in our analysis once we include information over different zenith angles. In this case,  only an overall normalization uncertainty would be relevant, which we do include in our calculations. We assume that refined theoretical uncertainties and dedicated measurements will be able to reduce it down to the 3\% level; however, we will also show how our results change when this is varied in the bracket between $1\%-5\%$. As for the ES cross section, we assume the corresponding uncertainty to be negligible.
\end{description}
After including all nuisance parameters, the predicted solar neutrino event rates at DUNE-sol read:
\begin{align}
    N^{\rm pred, s}_{ij} \left( \Theta, \xi_r, \varepsilon_{\alpha \beta} \right)
    &= \left[ N^{\rm test, s}_{\rm ES, \ce{^8B}}  \left( \Theta, \varepsilon_{\alpha \beta} \right)\right]_{ij} \left( 1 + \xi_{\ce{^8B}} \right) +  \left[ N^{\rm test, s}_{\rm CC, \ce{^8B}} \left( \Theta, \varepsilon_{\alpha \beta} \right) \right]_{ij}  \left( 1 + \xi_{\ce{^8B}} + \xi_{\rm CC}\right)   \nonumber \\
    &+  \left[ N_{\rm ES, \rm hep}^{\rm test, s}\left( \Theta, \varepsilon_{\alpha \beta} \right) \right]_{ij}  \left( 1 + \xi_{\rm{hep}} \right) + \left[ N_{\rm CC, \rm hep}^{\rm test, s} \left( \Theta, \varepsilon_{\alpha \beta} \right)\right]_{ij} \left( 1 + \xi_{\rm{hep}} + \xi_{\rm CC} \right)  \nonumber \\
    &+ B^s_{ij} \left( 1 + \xi_b \right), \qquad \mathrm{where}~s\equiv \mathrm{IN/OUT} \, .
\label{eq:Ntest-DUNE}
\end{align}
For JUNO-sol, on the other hand, there is no separation into IN/OUT event samples and therefore the sum over $s$ disappears from Eq.~\eqref{eq:chi2-solar}. In this case the predicted event rates read
\begin{align}
    N^{\rm pred}_{ij} \left( \Theta, \xi_r, \varepsilon_{\alpha \beta} \right)
    &= \left[ N^{\rm test}_{\rm ES, \ce{^8B}}  \left( \Theta, \varepsilon_{\alpha \beta} \right)\right]_{ij} \left( 1 + \xi_{\ce{^8B}} \right) +   \left[ N_{\rm ES, \rm hep}^{\rm test}\left( \Theta, \varepsilon_{\alpha \beta} \right) \right]_{ij}  \left( 1 + \xi_{\rm{hep}} \right)  \nonumber \\
    &+ B_{ij} \left( 1 + \xi_b \right) \, .
\label{eq:Ntest-JUNO}
\end{align}

The final ingredient in the $\chi^2$ computation in Eqs.~\eqref{eq:chi2-LBL} and~\eqref{eq:chi2-solar} is the expected \emph{true} event rates for each experiment. These are computed as the predicted event rates, setting all nuisance parameters to zero and assuming a set of \emph{true} oscillation parameters. While the common approach in the literature is to take them in agreement with the current best-fit values from global fits to neutrino data, such fits typically assume standard interactions only, while the inclusion of new physics effects could a priori affect their results. However, we highlight that:
\begin{itemize}
    \item the determination of $\theta_{13}$ is completely dominated by Daya-Bay~\cite{DayaBay:2022orm}, while the current precision on $\theta_{12}, \Delta m^2_{21}$ is largely dominated by JUNO 60-day reactor data~\cite{JUNO:2025gmd}. In spite of its low energies, the exquisite precision achievable at JUNO (with the full 6-year data set) will render it sensitive to the presence of matter effects in the oscillation probability~\cite{Li:2016txk, Khan:2019doq} and the inclusion of large enough NSI could  impact the determination of the solar oscillation parameters~\cite{Martinez-Mirave:2021cvh}. Nonetheless, Refs.~\cite{Martinez-Mirave:2021cvh, Khan:2019doq} show that, even for $\mathcal{O}(1)$ NSI coefficients, the best-fit values for the solar parameters would still lie within the allowed region at $1\sigma$ obtained in Ref.~\cite{JUNO:2025gmd}. We therefore neglect the impact of NSI on JUNO, and take the true values of the solar parameters in agreement with the best-fit from Ref.~\cite{JUNO:2025gmd}. In our fits, we include Gaussian pull terms to account for present uncertainties in the determination of $\sin^22\theta_{13},\, \sin^2\theta_{12}$ and $\Delta m^2_{21}$. In doing so, we neglect the (very mild) correlation between $\sin^2\theta_{12}$ and $\Delta m^2_{21}$. As we will discuss in Sec.~\ref{sec:res-solar}, our results are not expected to improve from the inclusion of a stronger prior on the solar oscillation parameters.  
    \item the determination of $\theta_{23}$ and $\Delta m^2_{31}$ is likely to be affected by NSI, mostly due to the presence of new degeneracies between standard and non-standard parameters. However, based on the results obtained in Ref.~\cite{Gonzalez-Garcia:2011vlg} we expect that, even in presence of NSI effects, the confidence regions would still include the best-fit values from Ref.~\cite{Esteban:2024eli}, which we choose here as true values for simplicity. At the same time, we do not impose any prior (external) constraints on these parameters in our fit, which is justified since in any case the current precision on the atmospheric parameters will be superseded by DUNE-LBL. As for the neutrino mass ordering, we choose it to be normal, but no large qualitative differences are expected for an inverted mass ordering.
    \item finally, the presence of NSI may impact the determination of $\delta$ at long-baseline experiments, see e.g. Refs.~\cite{Forero:2016cmb, Chatterjee:2020kkm, Liao:2016hsa, Coloma:2011rq}. However, the preference for certain values of $\delta$ from global analyses of neutrino oscillation data is still weak~\cite{Esteban:2024eli, Capozzi:2025wyn}. Thus, we take $\delta=0$ for simplicity as anticipated in Sec.~\ref{sec:theory}. 
\end{itemize}
Unless otherwise stated, the true event rates are always simulated taking the true values of the oscillation parameters as outlined above (summarized in Tab.~\ref{tab:osc-params}), and setting all NSI coefficients to zero. 

\begin{table}[tb!]
    \centering
    \begin{tabular}{c|c c c c c c }
         &  $\sin^2\theta_{12}$ & $\sin^22\theta_{13}$ & $\theta_{23}$ & $\Delta m^2_{21} [\mathrm{eV}^2]$  & $\Delta m^2_{31} [\mathrm{eV}^2]$  & $\delta$ \\ \hline
         True value & 0.3092 & 0.087 & $43.3^\circ$& $7.5 \times 10^{-5}$ & $2.51 \times 10^{-3}$ & 0 \\ 
         Uncertainty ($1\sigma$) & 0.0087 & 0.002 & -- & $0.12\times 10^{-5}$ & -- & --  
         \\ \hline
    \end{tabular}
    \caption{True values for the oscillation parameters and corresponding uncertainties assumed for the gaussian priors in our simulations. See text for details. }
    \label{tab:osc-params}
\end{table}

\section{Results}
\label{sec:results}

This section summarizes the main results from our analysis. Our results for NSI are presented separately for axial-vector interactions with electrons, vector interactions with quarks, and vector interactions with electrons. We then discuss the implications of our results in the context of SMEFT, and we also recast our sensitivity regions to light vector mediators for two representative $U(1)^\prime$ models. The section ends with a discussion of the impact due to systematic uncertainties on the results and the synergies existing between solar and LBL data.

\subsection{Sensitivities to NSI}
\label{sec:results-nsi}

\subsubsection{Axial-vector NSI with electrons}
\label{sec:res-axial}

For non-vanishing axial NSI with electrons oscillation probabilities would remain unaffected, but the detection cross section for ES may differ from the SM expectation. A relevant question to ask is how much JUNO-sol or DUNE-sol would be able to improve over current constraints from past solar neutrino experiments. Here we take as a reference the recent analysis of Borexino spectral data~\cite{Borexino:2017rsf} carried out in Ref.~\cite{Coloma:2022umy}, where bounds on axial NSI with electrons were obtained allowing all NSI to vary simultaneously in the fit. In order to quantitatively address this question, we take the $\chi^2_{\rm Borex}$ values obtained in Ref.~\cite{Coloma:2022umy} and define a new chi-squared function as
\begin{equation}
  \chi^2_{\rm EXP+Borex} = \chi^2_{\rm Borex} + \chi^2_{\rm EXP} \, ,
\end{equation}
where EXP = DUNE-sol, JUNO-sol. The expected sensitivities are derived requiring that $\Delta \chi^2_{\rm EXP+Borex} = \chi^2_{\rm EXP+Borex} - \chi^2_{\rm EXP+Borex, min}$ falls below a certain threshold (here, $\chi^2_{\rm EXP+Borex, min}$ stands for the global minimum). 

\begin{figure}[htb!]
    \centering
    \includegraphics[width=0.9\textwidth]{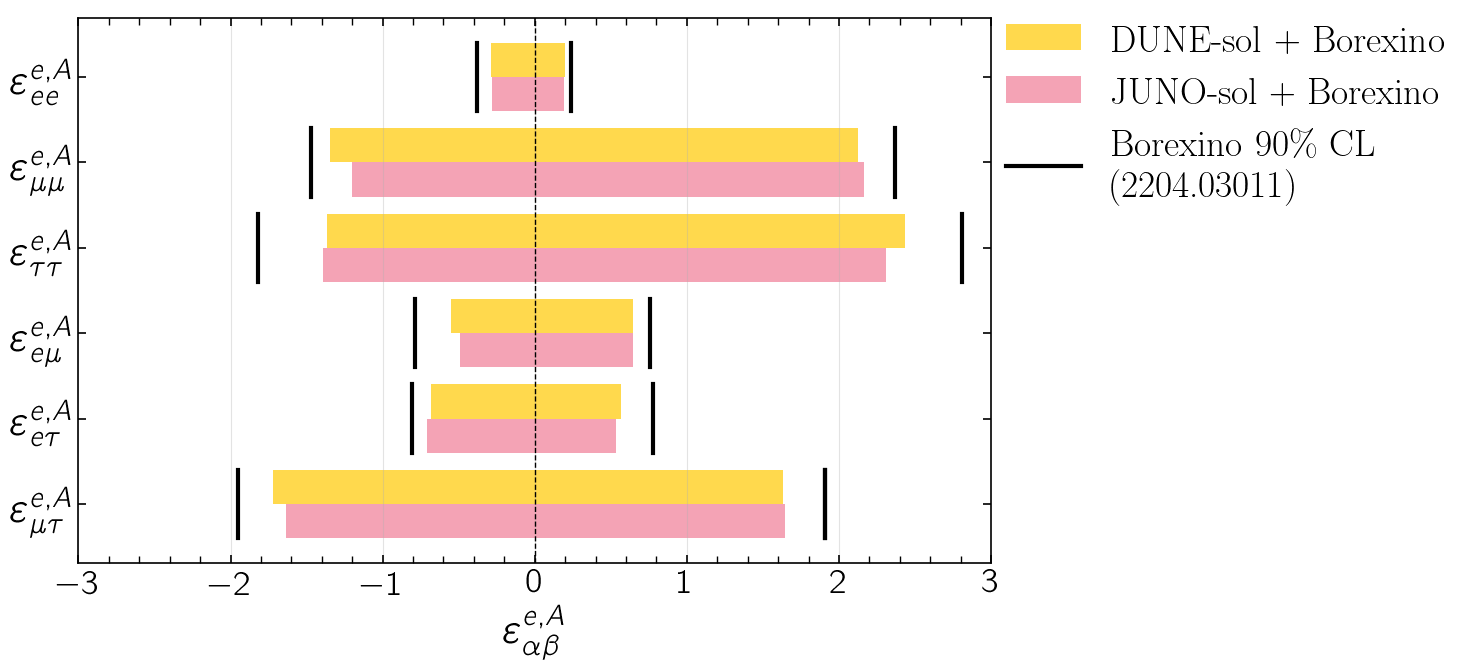}
    \caption{Expected improvement of the combination of DUNE-sol and JUNO-sol with the results from the fit to present Borexino spectral data from Ref.~\cite{Coloma:2022umy}. Colored bars show the 90\% CL (1 d.o.f.) allowed regions obtained from the combination of either DUNE-sol or JUNO-sol data with Borexino; vertical bars show the results for Borexino alone. For consistency, in this figure oscillation parameters have been fixed to the same values used in Ref.~\cite{Coloma:2022umy} with the exception of $\delta$, which is set to zero. All NSI parameters are simultaneously included in the fit. \label{fig:axial}}
\end{figure}

Our results are shown in Fig.~\ref{fig:axial}, where we compare the regions obtained as outlined above to the current bounds from Borexino alone. As can be seen, the results in the two cases are very similar and little to no improvement is expected from the combination with DUNE-sol (yellow bars) or JUNO-sol (pink bars). We can also see that JUNO-sol and DUNE-sol lead to very similar results, with only minor differences (which can be attributed to the finite resolution associated to our scan of the parameter space). 

\subsubsection{Vector NSI with quarks}
\label{sec:res-solar}

\begin{figure}[htb!]
    \centering
    \includegraphics[width=\linewidth]{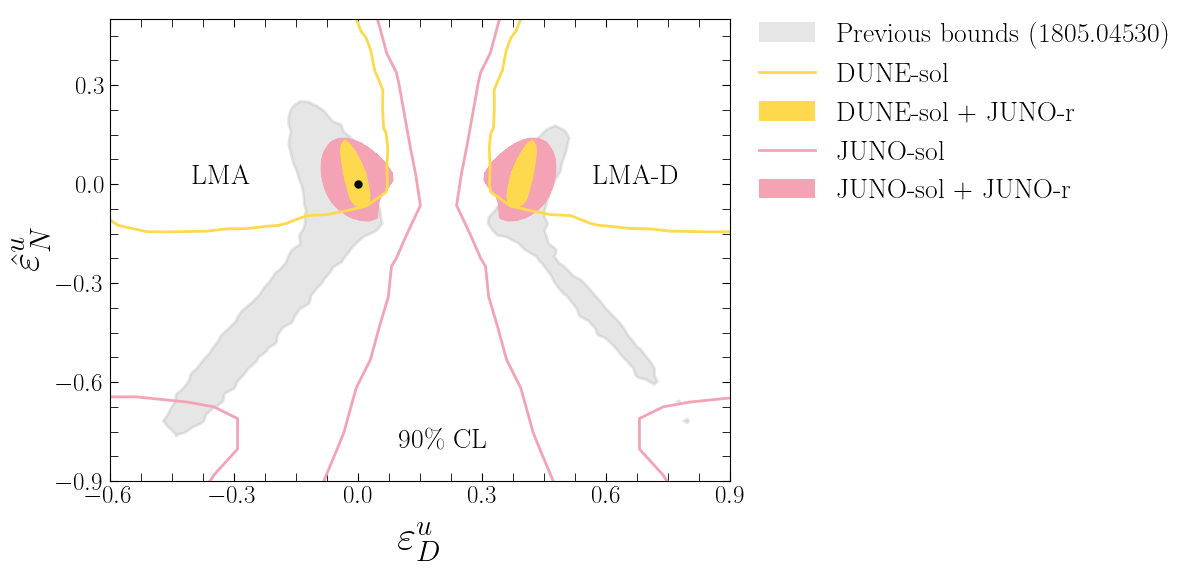} 
    \caption{Expected sensitivity regions at 90\% CL for 2 degrees of freedom (d.o.f.) for DUNE-sol (200~\ktyr) and JUNO-sol (200~\ktyr). Our results are marginalized over $ \Delta m^2_{21}$ and $ \theta_{12}$: colored shaded regions show our results including a gaussian prior in agreement with the first JUNO-r results~\cite{JUNO:2025gmd}, whereas the colored solid lines show the results obtained without imposing such a prior. The black dot indicates the SM hypothesis. Finally, we have defined $\hat \varepsilon_N \equiv \varepsilon_N e^{i\delta}$ in order to compare our results to the constraints from Ref.~\cite{Esteban:2018ppq} (shaded gray regions). We remind the reader that we have set $\delta=0$, and that the LMA-D solution is obtained for $\delta \to \pi - \delta$. \label{fig:sens-solar-NSI} }
\end{figure}

For NSI with quarks, the ES cross section would remain as in the SM but solar neutrino oscillations would be affected. Since these can be treated in a two-family approximation (see Sec.~\ref{sec:solar-probs}), the results mainly depend on four parameters: $\theta_{12}, \Delta m^2_{21}, \varepsilon_D $ and $\varepsilon_N$. Figure~\ref{fig:sens-solar-NSI} shows the resulting sensitivity regions at 90\% confidence level (CL) for NSI with up quarks, using the two-family parametrization, for JUNO-sol (pink) and DUNE-sol (yellow). As expected, there are two regions visible in this plot: the LMA region (which includes the SM point at $\varepsilon_N=0, \varepsilon_D=0$, marked with a black dot) and the LMA-D region, which requires a solar mixing angle in the higher octant as discussed in Sec.~\ref{sec:impact}. For comparison, we also show the allowed regions from a global fit to current neutrino oscillation data\footnote{We stress here that the transformation required to transform $H \to -H^*$ depends on the parametrization used. In particular, it is easy to see that using the parametrization of Ref.~\cite{Esteban:2018ppq}, the $\delta$ phase may be moved to the off-diagonal entry in the matter potential. This leads to an extra sign flip for $\varepsilon_N$ within the LMA-D region with respect to the results using our parametrization. }, taken from Ref.~\cite{Esteban:2018ppq}. 

As can be seen from the figure, both facilities are expected to significantly improve over present bounds on NSI from solar neutrino data (gray regions, taken from Ref.~\cite{Esteban:2018ppq}), with DUNE-sol providing superior sensitivity than JUNO-sol. Nonetheless, we should also highlight that our results include a prior on the solar oscillation parameters as provided by JUNO-r 60-day data~\cite{JUNO:2025gmd}, which are insensitive to NSI. Without this prior, the sensitivity of both DUNE-sol and JUNO-sol to NSI parameters would be severely degraded (indicated by the colored solid lines), which highlights the importance of having a precise determination of the neutrino parameters in presence of negligible matter effects, provided in this case by Daya-Bay and JUNO. Hence, through the rest of this work, we will always include a prior in agreement with the first results of JUNO-r in our simulations. Looking ahead to the future, this begs the question of whether the allowed confidence regions in Fig.~\ref{fig:sens-solar-NSI} would still improve if stronger priors on the solar parameters (as those expected for JUNO-r with its full exposure) were to be used. We find that, for the prior used, the sensitivity at both DUNE and JUNO is already limited by our assumptions regarding exposure, systematic uncertainties and backgrounds. As a result, the solar prior already acts as if it were effectively fixing the solar neutrino oscillation parameters to their true values, and no significant improvement is expected from the inclusion of a tighter prior on the solar parameters. 

\begin{figure}[htb!]
    \centering
    \includegraphics[width=0.95\linewidth]{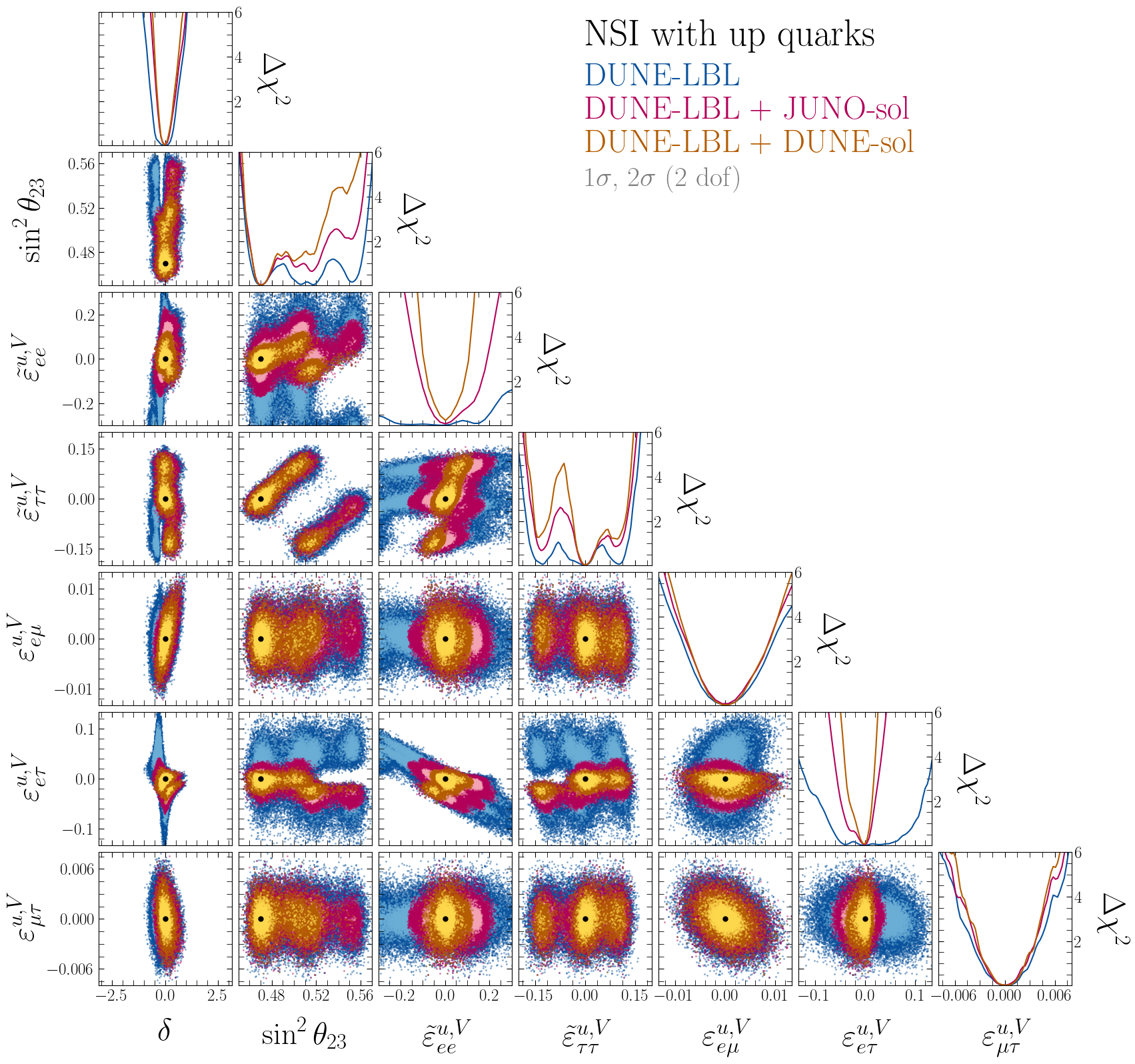}
    \caption{Expected sensitivity regions for NSI with up quarks, from the analysis of DUNE-LBL data alone (300~\ktMWyr; light/dark blue) and in combination with DUNE-sol (200~\ktyr; yellow/orange) or with JUNO-sol (200~\ktyr; pink/magenta). Panels in two dimensions show the sensitivity regions at $1\sigma, 2\sigma$ CL (for 2 d.o.f.), while the one-dimensional panels show the projected $\chi^2$ profile for a given parameter. Marginalization is always performed over the parameters not shown in a given panel, and gaussian priors are included on $\sin^22\theta_{13}, \sin^22\theta_{12}$ and $\Delta m^2_{21}$ based on current uncertainties from the analysis of reactor data (see Sec.~\ref{sec:chi2}). }
    \label{fig:tri-u}
\end{figure}

Next, let us address the potential gain in sensitivity when the results from future solar neutrino data are combined with the expected results from DUNE-LBL. Our main results are summarized in Fig.~\ref{fig:tri-u}, where we show one- and two-dimensional projections of the $\chi^2$ obtained for DUNE-LBL (light/dark blue), DUNE-LBL+JUNO-sol (pink/magenta) and DUNE-LBL+DUNE-sol (yellow/brown). Note that, since for NSI with quarks there are no effects in detection, the results for the diagonal parameters are presented in terms of $\tilde\varepsilon_{\alpha\alpha} \equiv \varepsilon_{\alpha\alpha} - \varepsilon_{\mu\mu}$ for $\alpha=e,\tau$. 
Moreover, we see that multiple degenerate solutions take place in the fit: this is expected \emph{a priori}, due to the simultaneous dependence of the oscillation probabilities on both standard and non-standard parameters (see e.g. Refs.~\cite{Kikuchi:2008vq, Coloma:2011rq,Liao:2016bgf,Liao:2016hsa} and references therein). For DUNE-LBL (blue regions), the most prominent degeneracies involve the atmospheric mixing angle and the NSI coefficients, where the correlation is strongest with $\tilde{\varepsilon}_{\tau\tau}^{u,V}$, a feature that is exacerbated by our chosen (non-maximal) $\theta_{23}$. The fit also shows strong correlations among $\varepsilon_{ee} - \varepsilon_{e\tau}$. Overall, our results for DUNE-LBL show a good agreement with past works on this topic~\cite{Coloma:2015kiu,deGouvea:2015ndi,Chatterjee:2021wac,Cherchiglia:2023aqp,Kopp:2025ffx,Liao:2016orc,Han:2019zkz}, bearing in mind the differences in the simulation details (beam configuration, exposure considered, etc), statistical treatment (bayesian vs frequentist) and number of free parameters considered in the fit.

Our results indicate that DUNE-LBL will be able to probe NSI coefficients at the level of $\mathcal{O}(10\%-20\%)$ for $\tilde\varepsilon_{\alpha\alpha}$ and for $\varepsilon_{e\tau}$, whereas for $\varepsilon_{e\mu}, \varepsilon_{\mu\tau}$ the sensitivities may reach the few percent level. On top of this, the addition of solar neutrino data breaks the strong correlation in the $\tilde\varepsilon_{ee}-\varepsilon_{e\tau}$ plane which automatically translates into a strong improvement in the results of the combined fit. The improvement is larger for DUNE-sol than for JUNO-sol, as can be seen from the comparison between the yellow/brown and pink/magenta regions. We attribute the better performance of DUNE to the inclusion of CC data, which adds a new handle to keep under control the systematic uncertainties affecting the flux normalization. A quantitative summary of our sensitivity limits, together with a comparison with current constraints, will be presented in Sec.~\ref{sec:summary}. We also highlight that in this work we focus on real NSI, and that the results may change when complex phases are included~\cite{Coloma:2015kiu, deGouvea:2015ndi, Coloma:2011rq}. 

While the results presented in this section only consider NSI with up quarks, let us briefly address the more general case with simultaneous couplings to both up and down quarks. For neutrino propagation, within the adiabatic approximation NSI mostly affect the mixing angle in matter at the neutrino production point. In full analogy to Eq.~\eqref{eq:matter-nsi}, it depends on:
\begin{equation}
    \varepsilon_{\alpha \beta}^\odot = \varepsilon_{\alpha \beta}^{e,V} + (2 + Y_n^\odot)\varepsilon_{\alpha \beta}^{u,V} + (1 + 2Y_n^\odot)\varepsilon_{\alpha \beta}^{d,V} \simeq \varepsilon_{\alpha \beta}^{e,V} + 2.5 \varepsilon_{\alpha \beta}^{u,V} + 2\varepsilon_{\alpha \beta}^{d,V} \, , 
\label{eq:solar-NSI}
\end{equation}
where we have taken $Y_n^\odot \sim 0.5$. Therefore, for solar neutrino experiments we expect our results to be qualitatively very similar for other combinations of quark couplings, after rescaling our results by an overall factor that takes into account this effect. This argument allows us to compare our results to those obtained in Ref.~\cite{Martinez-Mirave:2021cvh}, where a similar analysis was carried out for NSI with down-type quarks using the combination of solar neutrinos at HK and reactor neutrinos at JUNO. Doing so we obtain that the expected sensitivity for HK-sol+JUNO-r would be practically identical to that of JUNO-sol in spite of the much larger exposure considered in Ref.~\cite{Martinez-Mirave:2021cvh}, since their results are already limited by systematics. Although their assumed true values of the oscillation parameters and priors used do not exactly coincide with ours, we do not expect this to significantly affect the relative comparison between the two. 

Of course, once the adiabatic approximation is abandoned, the dependence of $Y_n$ with the distance to the center of the Sun leads to additional effects which can impact the resulting sensitivity. Nonetheless we expect such effects to be relatively small.

\subsubsection{Vector NSI with electrons} 

Finally let us consider the case of vector NSI with electrons, when new physics effects may impact both neutrino propagation as well as the detection cross section through ES (the latter being relevant for solar data, but not for LBL data). 

\begin{figure}[htb!]
    \centering
    \includegraphics[width=0.95\linewidth]{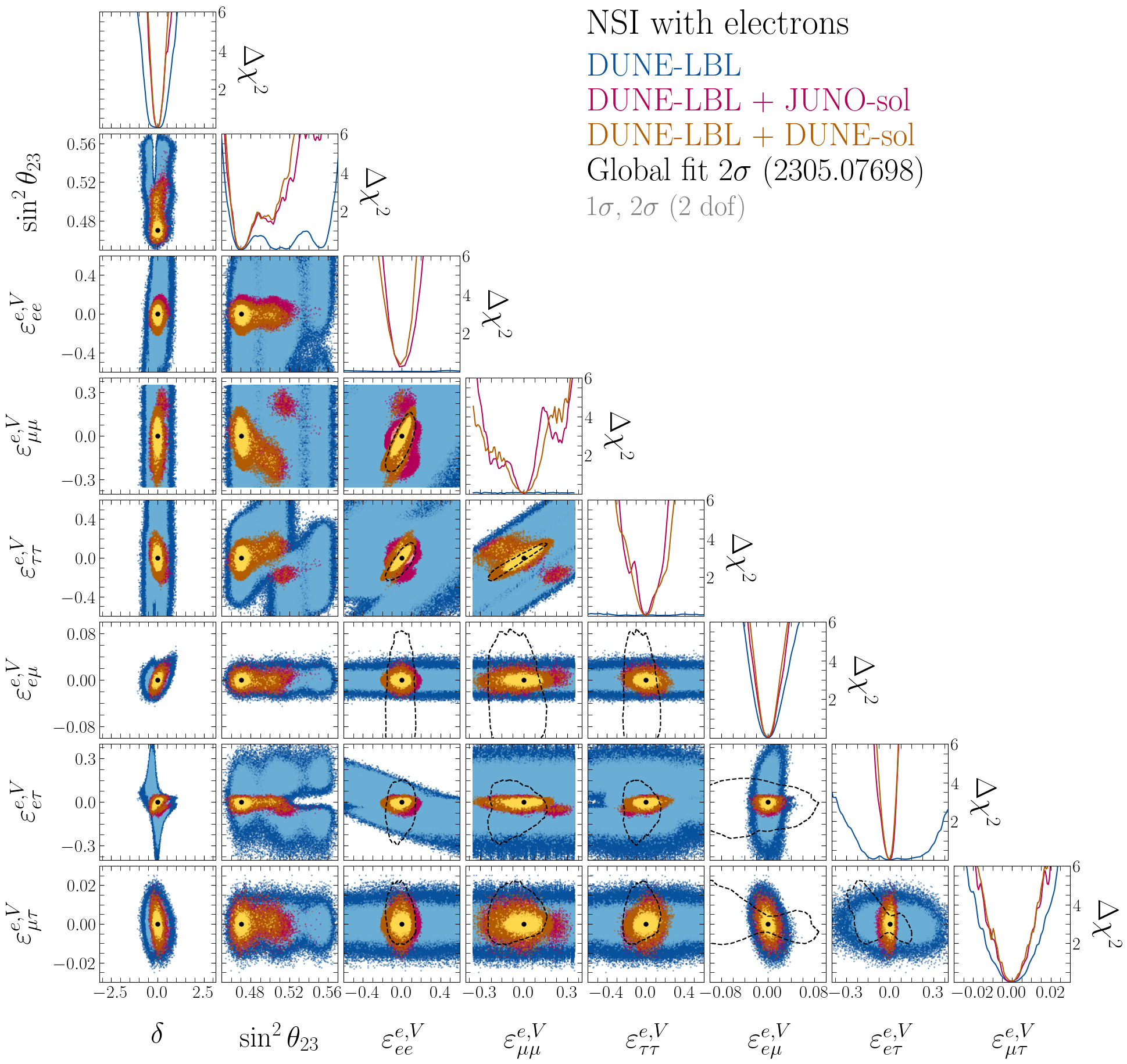}
        \caption{ Same as Fig.~\ref{fig:tri-u}, but for vector NSI with electrons. The calculation includes new physics effects on both the neutrino propagation as well as on the detection cross section through elastic scattering on electrons (relevant for solar data, but not for LBL data). Gaussian priors on $\sin^22\theta_{13}, \sin^22\theta_{12}$ and $\Delta m^2_{21}$ based on current uncertainties from the analysis of reactor data are included in both cases (see Sec.~\ref{sec:chi2}). For comparison, dashed black lines show the $2\sigma$ regions obtained from the latest global fit to neutrino oscillation data~\cite{Coloma:2023ixt}. }
    \label{fig:tri-e}
\end{figure}

Our results are shown in Fig.~\ref{fig:tri-e}, where we again compare the results for DUNE-LBL (light/dark blue) to those obtained from the combination of DUNE-LBL+JUNO-sol (pink/magenta) and DUNE-LBL+DUNE-sol (yellow/brown). One of the most striking features in this figure concerns the determination of the diagonal NSI parameters. As explained in Sec.~\ref{sec:theory}, the addition of solar neutrino data breaks the degeneracy among flavor-conserving NSI thanks to the impact of NSI on the detection cross section, allowing to obtain closed confidence regions for the three diagonal parameters separately. Moreover, in presence of NSI with electrons some of the solutions which were present for NSI with quarks (specifically, involving the atmospheric mixing angle) disappear, and only two of them remain at low confidence level. 

From the comparison of the sensitivity regions for DUNE and JUNO in Fig.~\ref{fig:tri-e}, we see that the two set of results show roughly the same general features. Overall we find a slightly better performance for DUNE than for JUNO, where the largest differences are observed in the $\varepsilon^{e,V}_{ee}-\varepsilon^{e,V}_{\mu\mu}$ and $\varepsilon^{e,V}_{ee}-\varepsilon^{e,V}_{\tau\tau}$ planes. A quantitative summary of our sensitivity limits, together with a comparison with current constraints, will be presented in Sec.~\ref{sec:summary}.

\subsection{Sensitivity to SMEFT operators}
\label{sec:res-SMEFT}

So far, our results have been derived including all possible flavor structures for the NSI operators in the WEFT. As outlined in Sec.~\ref{sec:theory} (see also Refs.~\cite{Coloma:2024ict, Breso-Pla:2023tnz}), the results for flavor-conserving NSI operators may be directly matched onto the SMEFT after taking into account the running of the operators and appropriate matching conditions, without having to include effects in production and detection processes. This allows for an automatic reinterpretation of our results as sensitivities to SMEFT operators (or combinations thereof). In this section we will first discuss how our results would be impacted if flavor-violating operators are turned off in the analysis; next, we will also briefly comment on the implications of flavor-violating interactions in the context of the SMEFT.  

According to the results in Ref.~\cite{Coloma:2024ict}, neutrino oscillation data bring new information onto the global fit to SMEFT thanks to the inclusion of new constraints on $\varepsilon_{\tau\tau}^{\oplus}$, and on a combination of NSI operators that participates in the deuterium breakup cross section, relevant for SNO. A priori, the signals studied in this work would be directly sensitive to $\tilde\varepsilon_{\tau\tau}^\oplus$ in the case of NSI with quarks (which, in combination with the constraints on $\varepsilon_{\mu\mu}^{q,V}$ from CE$\nu$NS, allow to constrain $\varepsilon_{\tau\tau}^\oplus$), or even directly on $\varepsilon_{\tau\tau}^{e,V}$ for NSI with electrons. In the case of DUNE-LBL alone (blue regions in Figs.~\ref{fig:tri-u} and~\ref{fig:tri-e}) a strong degeneracy in the $\tilde\varepsilon_{ee}^\oplus - \varepsilon_{e\tau}^\oplus$ plane severely degrades the sensitivity to $\tilde\varepsilon_{ee}^\oplus$. As a result, whenever the off-diagonal couplings are set to zero (as is the case of interest in this subsection) the sensitivity of DUNE-LBL to NSI improves noticeably. However, once solar data is included this is no longer the case, since the latter is very sensitive to the $\varepsilon_{e\tau}^\oplus$ direction and severely bounds this operator. This results into practically vanishing correlations between off-diagonal and diagonal operators \emph{once all datasets are combined}, and implies that the bounds on the flavor-conserving operators would remain practically unaffected if the flavor-violating operators are turned off in our analysis (this has been explicitly checked in our simulations and therefore the results are not repeated here). Considering our results for vector operators in Figs.~\ref{fig:tri-e} and~\ref{fig:tri-u}, we find that none of the combinations of experiments studied in this work will be able to improve over current constraints on this parameter derived in Ref.~\cite{Coloma:2023ixt}, and therefore we do not expect future constraints coming from either DUNE or JUNO to have a significant impact on SMEFT global fits. However, the situation may be different for axial-vector operators involving quarks: these enter the NC cross section relevant for DUNE-sol, in analogy with the deuterium breakup cross section measured at SNO, and therefore may be able to provide important constraints in this direction. As the number of NC events is subleading, this would require DUNE to be able to separate NC and CC events, see Ref.~\cite{Meighen-Berger:2024xbx}. The study of this channel is left for future work.

Next, let us comment on the case with flavor-violating operators. As mentioned before, at first sight this scenario would demand a dedicated study to simultaneously include flavor-changing effects in production, propagation and detection, since the same (lepton-flavor-violating) operator in the SMEFT can simultaneously lead to CC-NSI and NC-NSI operators in the WEFT (see e.g. the discussion in Refs.~\cite{Falkowski:2019xoe, Coloma:2024ict}). The results from reactor experiments (which we used here to provide prior constraints on the standard oscillation parameters) may also be sensitive to new physics in production and propagation at a similar level (see e.g. Refs.~\cite{Chaves:2021kxe, Gonzalez-Alonso:2026sgl}), which would need to be carefully included. However, even with these caveats it is possible to make an educated guess as to which operators are more likely to fall beyond the reach of DUNE-sol and JUNO-sol. 

To begin with, we note that the matching conditions between SMEFT and WEFT operators imply that there are only two types of operators that can simultaneously generate NSI in production, detection and propagation: vertex corrections, and four-fermion operators. As the former are tightly constrained from EW precision observables, we will focus on the latter here. In the case of new interactions with electrons, in the SMEFT the same operators will lead to effects in detection and in propagation, exactly as in the NSI formalism, while no effects are expected in production (since it involves a quark vertex). However, the bounds from charged LFV searches are fierce, at the level of $\mathcal{O}(10^{-4})$~\cite{Fernandez-Martinez:2024bxg}. Although our analysis includes only NSI in propagation, it seems unlikely that the sensitivity of either of the facilities considered here will be able to reach a similar level of precision. Conversely, for new interactions with quarks, the discussion depends on the lepton flavors participating in the new interaction:
\begin{description}
    \item[For $e-\tau$ and $\mu-\tau$ operators,] a plethora of bounds on semileptonic $\tau$ decays severely constrains the existence of lepton-flavor violating transitions, at the level of $\mathcal{O}(10^{-4})$~\cite{Fernandez-Martinez:2024bxg}. Again in this case, we do not expect either of the facilities considered to reach a similar level of sensitivity. This is further supported by the results obtained in Ref.~\cite{Kopp:2025ffx} where a similar sensitivity was only obtained for DUNE-LBL using the near detector data, for a very reduced subset of SMEFT operators with a different Lorentz structure, and using several simplifying assumptions (namely, including only one operator at a time, and in the absence of shape uncertainties). 
    \item[For $e-\mu$ operators, ] the impact of flat directions and nuclear uncertainties significantly relaxes the fit when multiple operators are included simultaneously~\cite{Fernandez-Martinez:2024bxg}. The addition of data from short-baseline oscillation experiments~\cite{Coloma:2024ict} improves some of these limits, which are at the $\sim \mathcal{O}(10^{-2})$ level. This set of operators looks more promising since our analysis shows that, considering only NSI in propagation, both DUNE-sol and JUNO-sol (in combination with DUNE-LBL) will reach a similar sensitivity for $\varepsilon_{e\mu}^{f,V}$. A relevant question is whether this will still be the case when NSI in production and detection are also included in the analysis, or whether cancellations will lead to a significant reduction in sensitivity. In particular we highlight that, for SMEFT operators involving quarks, simultaneous effects in production, detection, and propagation can only arise from $[c_{lq}^{(3)}]_{\alpha\beta11}$, which only generates left-handed operators in the WEFT basis. In order to evaluate the sensitivity to this operator, the possibility of having indirect cancellations in the experimental observables would need to be carefully considered~\cite{Falkowski:2019xoe, Breso-Pla:2023tnz, Coloma:2024ict, Falkowski:2021bkq, Kopp:2025ffx, Gonzalez-Alonso:2026sgl}. 
\end{description}

We finish this section stressing that the discussion above is centered on new operators with a vector or axial-vector structure, as these are the focus of the present work. However, solar neutrino experiments may also be sensitive to operators with other Lorentz structures affecting production and/or detection. 

\subsection{Results for light \boldmath{$Z^\prime$} mediators}
\label{sec:results-Zpr}

As outlined in Sec.~\ref{sec:theory}, the EFT framework used for NSI can also be used to study the sensitivity of oscillation experiments to vector (\emph{aka}, $Z^\prime$) mediators, as long as the mass of the mediator is above the typical momentum transfer of the detection process. For $^8\rm{B}$ neutrinos, this imposes a lower bound on $M_{Z'} \gtrsim 10~\mathrm{MeV}$; below this value, a full treatment that takes into account the momentum dependence in the ES cross section would be needed. While we leave the study of such regime for future work, here we have derived the expected sensitivities in the mass region above 10~MeV. 

Focusing on models that are anomaly-free in the presence of right-handed neutrinos, we have considered four representative examples: (i) a $B-L$ model, where oscillation probabilities would remain unaffected and the main sensitivity comes exclusively from the impact of the mediator in the detection cross section for ES; and (ii) a $B-3L_e$ model, where both oscillations and detection would be affected; (iii) $B-3L_\mu$ and $B-3L_\tau$, where only oscillations would be affected but no scattering effects would take place for solar neutrino experiments.  

\begin{figure}[htb!]
    \centering
    \includegraphics[width=\linewidth]{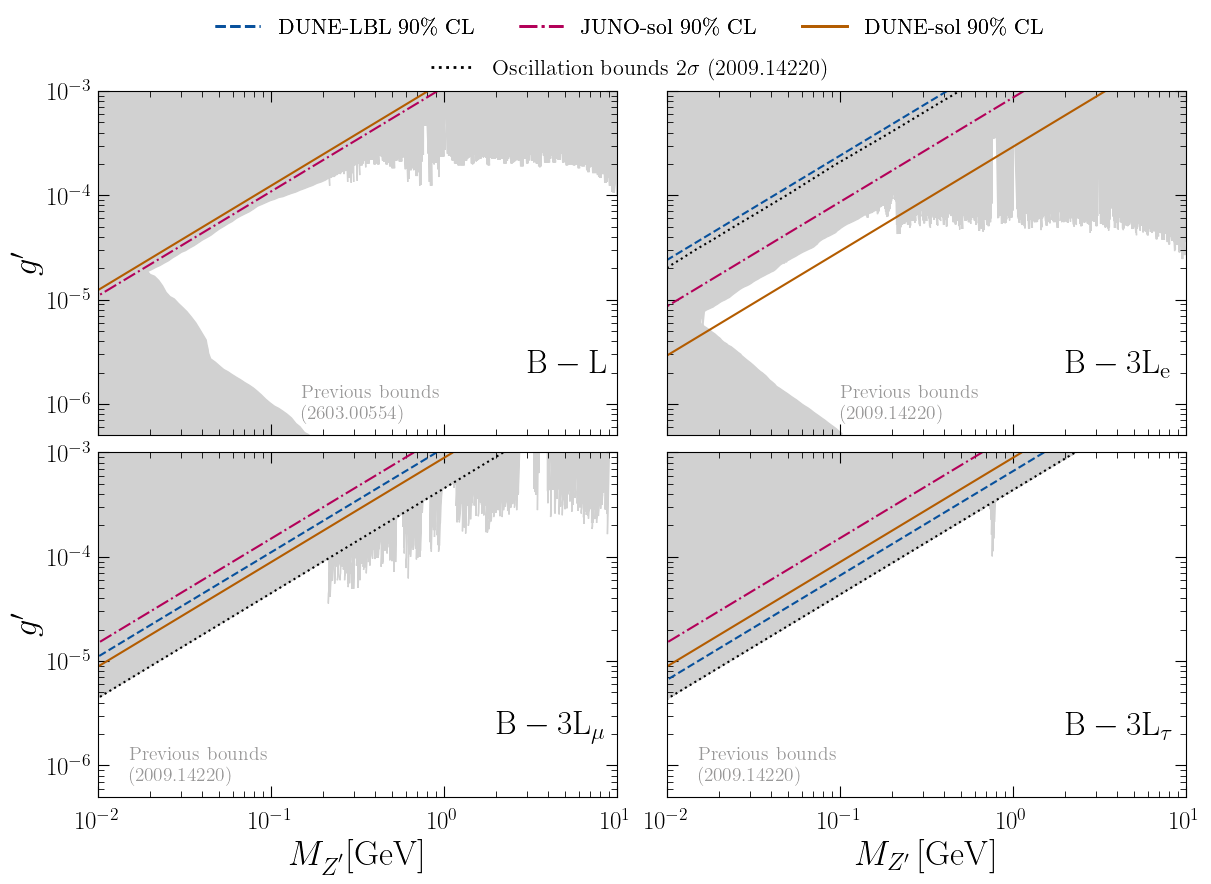} 
    \caption{Expected sensitivities to new interactions mediated by a light $Z^\prime$, for a $B-L$ model (upper left panel), a $B-3L_e$ model (upper right panel), a $B-3L_\mu$ model (lower left panel) and a $B-3L_\tau$ model (lower right panel). Previous constraints (gray areas) are taken from Refs.~\cite{DeRomeri:2026prc, Coloma:2020gfv}.  In all panels except for the $B-L$ model, the $2\sigma$ limit from a global fit to oscillation data~\cite{Coloma:2020gfv} is shown separately, so the difference with our results can be better appreciated. Our sensitivity limits (colored lines) are computed in all cases at 90\% CL (for 1 dof), and for our default choice of systematic uncertainties (see Sec.~\ref{sec:chi2} for details).}
    \label{fig:LM}
\end{figure}

\begin{table}[t]
    \centering
    \renewcommand{\arraystretch}{1.25}
    \begin{tabular}{l ccc}
        \toprule
        & \multicolumn{3}{c}{$g^\prime/M_{Z^\prime}$ at 90\% CL $\;[10^{-6}~\mathrm{MeV}^{-1}]$} \\
        \cmidrule(lr){2-4}
        Model & DUNE-LBL & JUNO-sol & DUNE-sol \\
        \midrule
        $B-L$       & --    & $1.2$ & $1.2$ \\ 
        $B-3L_e$    & $2.2$ & $0.8$ & $0.3$ \\
        $B-3L_\mu$  & $1.1$ & $1.5$ & $0.9$ \\
        $B-3L_\tau$ & $0.7$ & $1.5$ & $0.9$ \\
        \bottomrule
    \end{tabular}
    \caption{Expected 90\% CL upper limits on $g^\prime/M_{Z^\prime}$, in units of $10^{-6}~\mathrm{MeV}^{-1}$, for different $U(1)^\prime$ models and experimental configurations. DUNE-LBL is insensitive to the $B-L$ model and hence no limit is shown in this case. }
    \label{tab:Zpr}
\end{table}
Our results for light mediators are summarized in Tab.~\ref{tab:Zpr} and Fig.~\ref{fig:LM}, which compares the expected sensitivities (colored lines) to current limits (gray areas) taken from Refs.~\cite{Coloma:2020gfv,DeRomeri:2026prc}. 
Limits from a global fit to oscillation data~\cite{Coloma:2020gfv} are shown separately, so the difference with our results can be better appreciated (we highlight, however, that the results from Ref.~\cite{Coloma:2020gfv} did not include the effects of the new interactions in ES at detection, and therefore may be regarded as conservative). As can be seen from Fig.~\ref{fig:LM}, the sensitivity to $B-L$ would be very similar for both facilities and unable to improve over current limits (in line with our conclusions for axial NSI with electrons, see Sec.~\ref{sec:res-axial}). 
In turn, for the $B-3L_e$ model we obtain much better sensitivities for solar neutrinos than for DUNE-LBL. In this case, some (modest) improvement could be expected over current bounds, but only for DUNE-sol. Finally, for $B-3L_\tau$ the sensitivity of DUNE-LBL is slightly better than that of solar neutrino facilities, whereas for $B-3L\mu$ all facilities give similar results. 

\subsection{Impact of systematic uncertainties. Complementarity between data sets.}
\label{sec:synergies}

\begin{figure}[htb!]
    \centering
    \includegraphics[width=0.95\linewidth]{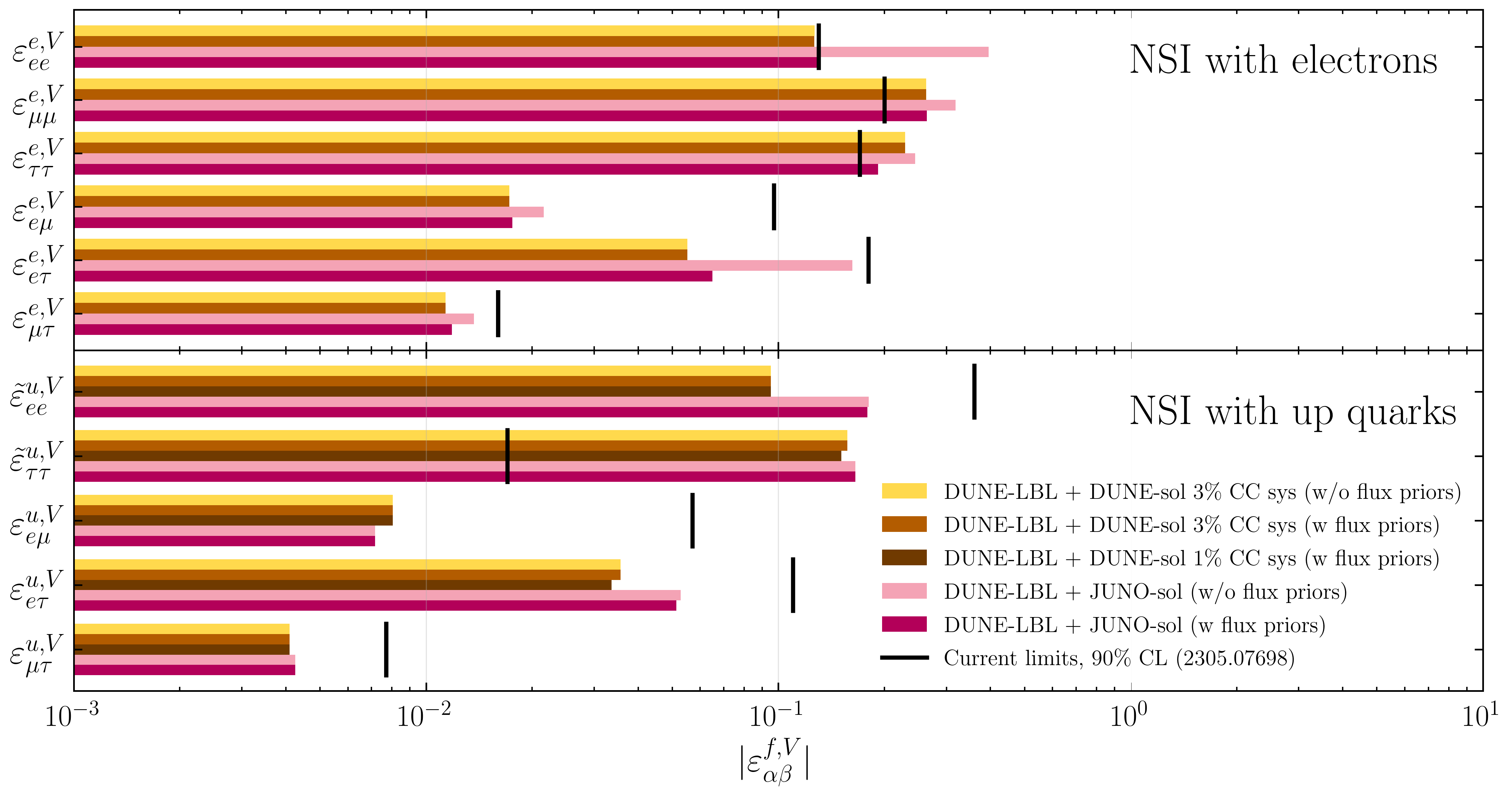}
    \caption{ Expected sensitivity regions at 90\% CL for 1 d.o.f., for NSI with electrons (top panel) and with quarks (bottom panel), for different combinations of experiments as specified in the legend. All NSI operators with the corresponding matter fermion are included simultaneously in the fit, and the resulting sensitivities are obtained after marginalization over all standard and non-standard parameters.  Results labeled as ``w/o flux priors'' have been obtained leaving the flux normalization completely free in the fit, whereas our nominal results assume prior uncertainties as outlined in Sec.~\ref{sec:chi2}. In all cases, present uncertainties on $\theta_{12}, \Delta m^2_{31}$ and $\theta_{13}$ have been considered as priors in the fit, see Tab.~\ref{tab:det-params}. For comparison, current limits are also indicated by the vertical black lines, as obtained from the global fit to oscillation data in Ref.~\cite{Coloma:2023ixt}. \label{fig:priors-sys}}  
\end{figure}

Before concluding this section, let us analyze the robustness of our results against the main systematic uncertainties included in our analysis. Figure~\ref{fig:priors-sys} shows our sensitivity to NSI (at 90\% CL), and how these are impacted by the most relevant systematic uncertainties included in the fit: solar neutrino flux uncertainties (relevant for both experiments), and neutrino CC cross section uncertainties (only relevant for DUNE-sol). Pink/magenta regions correspond to the results of the joint analysis of DUNE-LBL and JUNO-sol, while yellow/brown regions correspond to the joint analysis of DUNE-LBL and DUNE-sol. Our results are also compared to current bounds from the global fit to neutrino oscillation data in Ref.~\cite{Coloma:2023ixt} where, in the case of NSI with electrons, the impact of NSI on the ES cross section has also been included. 

Let us first address the impact on JUNO-sol. Since it only has an ES sample, \emph{a priori} we would expect it to be relatively fragile against the impact of flux uncertainties in the fit. The magenta regions in Fig.~\ref{fig:priors-sys} show the results for our default choice of systematics, which includes gaussian priors on the solar neutrino flux components as outlined in Sec.~\ref{sec:chi2}. Conversely, the light pink bands show our results when the priors are removed, leaving the flux normalization completely free in the fit. Contrary to expectation, we find that the results for the combination of DUNE-LBL+JUNO-sol are mildly affected by this change with the sole exception of NSI with electrons, when the sensitivity to $\varepsilon_{ee}^{e,V}$ gets worsened by a factor of $\sim 4$, and $\varepsilon_{e\tau}^{e,V}$ by a factor of $\sim 2$. 

For DUNE-LBL+DUNE-sol, the impact due to the flux priors is even lower and the sensitivities remain unaffected, as can be seen from the comparison between the yellow bands (no priors) and light brown bands (which include our default priors). Finally, the bottom panel in Fig.~\ref{fig:priors-sys} also shows the expected improvement for DUNE if the CC cross section uncertainties were to be reduced from our default 3\% to an optimistic 1\%. The comparison of the light brown and dark brown regions shows that no improvement is expected from a reduction of this uncertainty below the 3\%, contrary to expectation. 

\begin{figure}[htb!]
    \centering
    \includegraphics[width=0.97\linewidth]{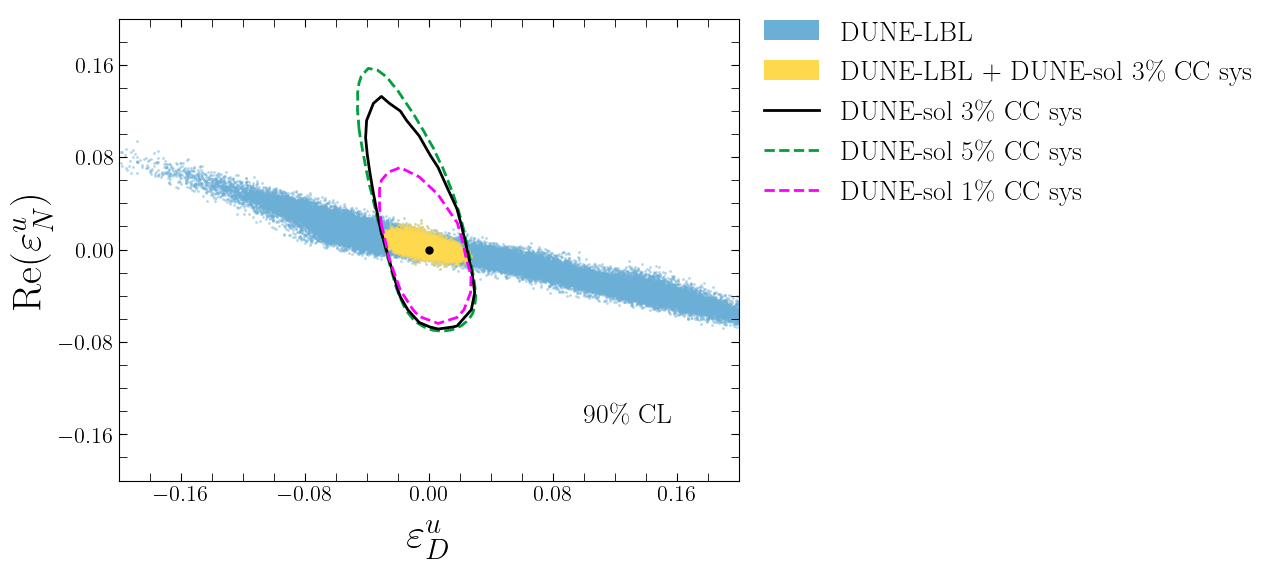} 
    \caption{ Interplay of DUNE-LBL and DUNE-sol data, projected onto plane of the effective NSI couplings in two families that are relevant for solar neutrino analyses (recall that for DUNE-LBL $\varepsilon_N$ has a small imaginary part, whereas solar data is simulated with $\mathrm{Im} ( \varepsilon_N )= 0$). The colored lines show our DUNE-sol results for different assumptions of the CC systematic uncertainties (CC sys), while the shaded blue area shows the DUNE-LBL result. The shaded yellow area corresponds to the combination of DUNE-LBL and DUNE-sol, for our default assumption of CC systematic uncertainties. All contours are shown at 90\% CL, for 2 d.o.f., after marginalization over parameters not shown. We highlight that this figure includes all NSI coefficients simultaneously, and that smaller regions might be obtained for DUNE-LBL if this assumption were relaxed, see Sec.~\ref{sec:theo-lbl} for details. \label{fig:epsD-epsN}}
\end{figure}

The (surprisingly) mild dependence of our results against systematic uncertainties can be attributed to two key observations. On one hand, since DUNE-sol includes a CC sample in addition to the ES sample, this makes the analysis more robust than for JUNO-sol. However, the most important effect comes from the strong synergy between LBL and solar data, shown in Fig.~\ref{fig:epsD-epsN} taking DUNE as an example. In this figure we have projected the DUNE-LBL sensitivity region (shaded blue area) onto the $\varepsilon_D, \varepsilon_N$ plane, comparing the results to the sensitivity contours for our DUNE-sol analysis (colored lines) obtained under different assumptions for the CC systematic error. As clearly shown, for DUNE-sol the assumed prior mostly affects the determination of $\varepsilon_N$; conversely, the determination of $\varepsilon_D$ remains rather robust thanks to the inclusion of day/night information (for a detailed discussion, see App.~\ref{app:DN}). The combination with DUNE-LBL, for which the allowed regions have a very different slope in this parameter space, yields a final result that is completely independent of the systematic error assumed (shaded yellow region). We conclude that the combination with DUNE-LBL data is what truly makes our results resilient against CC uncertainties at DUNE-sol. The same reasoning applies to the combination of JUNO-sol and DUNE-LBL data (not shown here), albeit in this case the lack of a CC sample makes the combination slightly less robust, as outlined above.

From these considerations we expect that the impact of systematic uncertainties in the solar analysis will be larger for the case of light mediators: in the case of $B-L$ this is obvious, since DUNE-LBL is completely insensitive to this model as it does not impact oscillations. Taking this model as an example, we have computed how our results would change for different assumptions on the systematic uncertainties. For DUNE-sol we have varied the CC cross section uncertainty, and obtained: 
\begin{equation}
\begin{aligned}
    \frac{g'}{M_{Z'}} &\leq 1.35 \times 10^{-6}~\mathrm{MeV^{-1}} \quad (\text{DUNE-sol, 5$\%$ CC sys}),    \\ 
    \frac{g'}{M_{Z'}} &\leq {1.24} \times 10^{-6}~\mathrm{MeV^{-1}} \quad (\text{DUNE-sol, 3$\%$ CC sys -- default}) , \\
    \frac{g'}{M_{Z'}} &\leq 0.98 \times 10^{-6}~\mathrm{MeV^{-1}} \quad (\text{DUNE-sol, 1$\%$ CC sys}).
\end{aligned}
\end{equation}
Instead, for JUNO-sol we have studied how the priors on the solar flux normalization affects the sensitivity to this model:
\begin{equation}
\begin{aligned}
    \frac{g'}{M_{Z'}} &\leq 1.13 \times 10^{-6}~\mathrm{MeV^{-1}} \quad (\text{JUNO-sol, without flux priors}),    \\
    \frac{g'}{M_{Z'}} &\leq 1.09 \times 10^{-6}~\mathrm{MeV^{-1}} \quad (\text{JUNO-sol $8\%$ \ce{^8B}, $16\%$ hep -- default}),    \\ 
    \frac{g'}{M_{Z'}} &\leq {1.01} \times 10^{-6}~\mathrm{MeV^{-1}} \quad (\text{JUNO-sol $4\%$ \ce{^8B}, $8\%$ hep}).
\end{aligned}
\end{equation}
We therefore see that the sensitivity to the $B-L$ model at both JUNO-sol and DUNE-sol would be sensitive to the systematic uncertainties assumed (with an impact on the final limit at the 5\%-20\% level).

\section{Summary and Conclusions}
\label{sec:summary}

In this work we have studied the sensitivity to neutral-current Non-Standard neutrino Interactions (NSI) with electrons and quarks at DUNE and JUNO. Our analysis differs significantly from past literature on several aspects, with important improvements. Most notably our analysis of DUNE includes, for the first time, the combination of  long-baseline (DUNE-LBL) and solar neutrino (DUNE-sol) data: important synergies between the different data sets lead to a considerable improvement in the new physics reach for DUNE with respect to the results expected for DUNE-LBL data alone. We have also recomputed the sensitivity of DUNE to NSI in propagation using the TDR configuration~\cite{DUNE:2020ypp}, including all standard and non-standard operators \emph{at once} in our analysis, and derived the expected frequentist sensitivity regions. Besides DUNE we have also studied in detail the physics reach of JUNO which, besides the medium-baseline reactor data, is also expected to collect a large sample of solar neutrino events (JUNO-sol). 

Our computation for solar neutrino transitions relies on the adiabatic approximation, but includes a detailed treatment of the day-night asymmetry, and subleading effects due to non-zero $\theta_{13}$ have also been consistently included. In this work we have considered two types of signals from solar neutrinos: elastic scattering (ES) on electrons (relevant for JUNO-sol and for DUNE-sol) and electron neutrino charged-current (CC) scattering (relevant for DUNE-sol). The inclusion of the former allows to obtain additional sensitivity to NSI with electrons, while the latter helps to make the DUNE-sol results robust against the impact of systematic uncertainties on the solar neutrino fluxes. Our simulations also include the most relevant background contributions, energy resolution effects, as well as signal and background systematic uncertainties for both facilities. We note, however, that both JUNO and DUNE will have to face several important challenges in order to reach the level of sensitivities obtained in this work using solar neutrino data. Most notably, our results rely on the assumption that background levels can be kept under control while keeping a relatively low detection threshold for DUNE (at 5~MeV). It is also worth pointing out that the results derived in this work unavoidably rely on the current determination of the solar neutrino parameters in presence of negligible matter effects (currently dominated by JUNO reactor data): without it, the sensitivity of both DUNE-sol and JUNO-sol to new interactions is severely degraded, as shown in Fig.~\ref{fig:sens-solar-NSI}. At the same time, a more precise determination of the solar oscillation parameters does not lead to any further improvement in the sensitivity to NSI. 

\begin{figure}[htb!]
    \centering
    \includegraphics[width=0.95\linewidth]{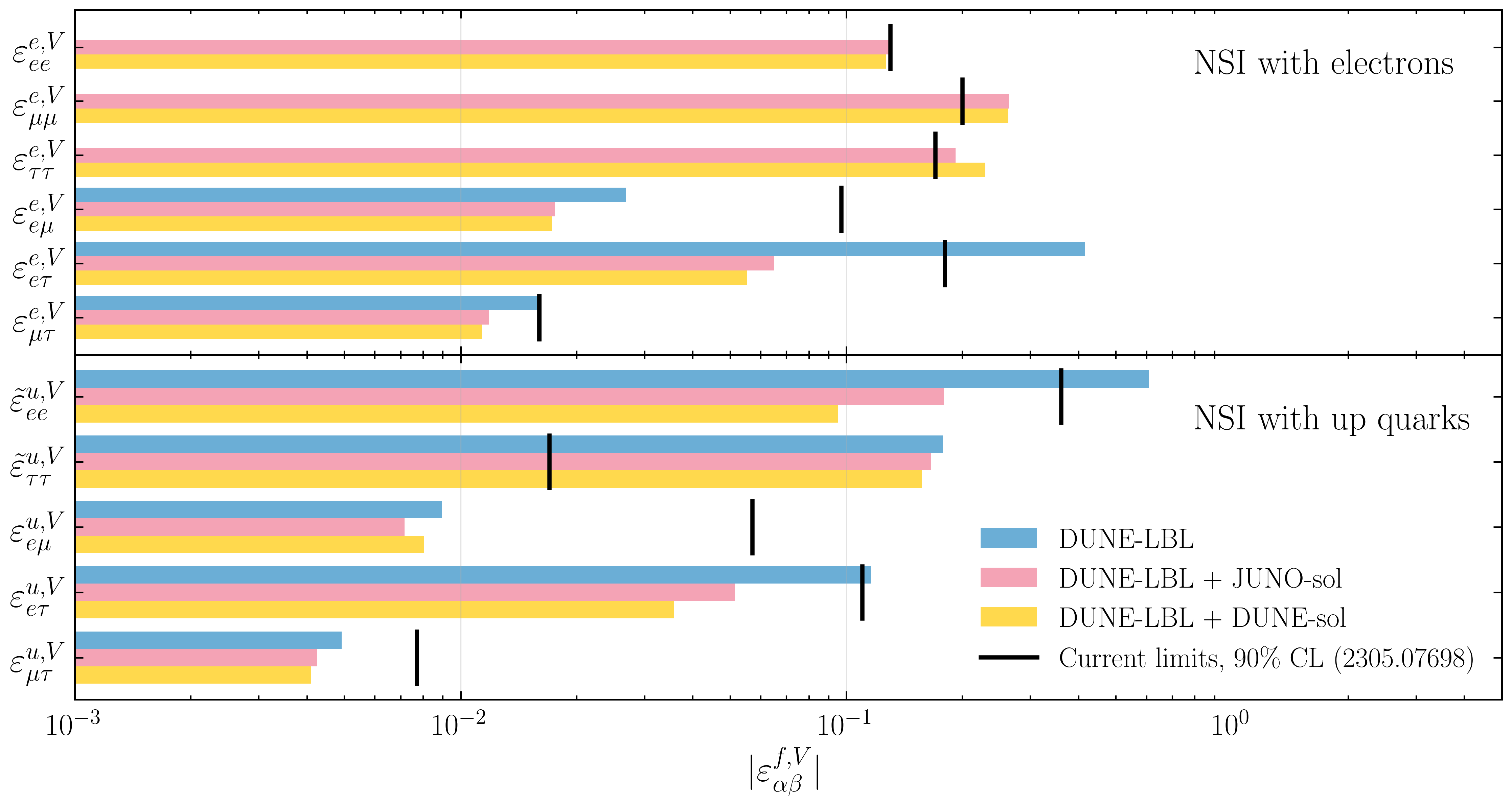}
    \caption{ Summary of the expected sensitivity regions at 90\% CL for 1 d.o.f., for NSI with electrons (top panel) and with quarks (bottom panel), for DUNE long-baseline alone (DUNE-LBL) as well as for the combination of DUNE-LBL with DUNE solar (DUNE-sol) and JUNO solar (JUNO-sol) data. All NSI operators with the corresponding matter fermion are included simultaneously in the fit, and the resulting sensitivities are obtained after marginalization over all standard and non-standard parameters. For comparison, vertical black lines indicate current limits from a global fit to oscillation data~\cite{Coloma:2023ixt}. We remind the reader that, in the absence of NSI effects on detection, oscillation experiments alone are only sensitive to two differences between flavor-diagonal coefficients, which we choose as $\tilde\varepsilon_{\alpha\alpha}^{f,V} = \varepsilon_{\alpha\alpha}^{f,V} - \varepsilon_{\mu\mu}^{f,V}$. Since DUNE-LBL data is insensitive to diagonal NSI with electrons individually, no blue bars are shown for these in the upper panel.   \label{fig:summary}}
\end{figure}

We have first studied the potential of both DUNE-sol and JUNO-sol to constrain axial-vector NSI with electrons (where the sensitivity comes exclusively from the impact on the scattering cross section). Unfortunately, our results show that neither DUNE-sol nor JUNO-sol (for which we obtain similar sensitivities) will be able to improve over current constraints from Borexino. 

Next we have focused on the sensitivities to vector NSI, paying particular attention to the combination of solar neutrino data with DUNE-LBL data. Quantitatively, our results for vector NSI are summarized in Fig.~\ref{fig:summary}, where we show the expected sensitivities at 90\% CL for NSI with electrons (top) and up quarks (bottom), for different combinations of experiments. Our results can be summarized as follows:
\begin{description}
    \item[for vector NSI with quarks,]  
    we find that the obtained sensitivity for JUNO-sol is practically identical to the results obtained for Hyper-Kamiokande in Ref.~\cite{Martinez-Mirave:2021cvh} in spite of the much larger statistics considered for the latter. For DUNE-sol,  the obtained sensitivity is better than for JUNO-sol, partly due to the combination between the ES and CC event samples. Also, while DUNE-LBL on its own is only able to improve over current limits for $\varepsilon_{e\mu}^{u,V}$ and $\varepsilon_{\mu\tau}^{u,V}$, this changes when solar neutrino data is added thanks to the breaking of important degeneracies in the NSI parameter space. In particular, we find that the addition of solar data leads to an improvement of the sensitivity to $\tilde\varepsilon_{ee}^{u,V}$ by a factor of 6 for DUNE-sol (or by a factor of 3 for JUNO-sol). The sensitivity to $\varepsilon_{e\tau}^{u,V}$ also improves by a factor of $\sim 3$ with respect to the result for DUNE-LBL alone. Overall, we find that the combination of DUNE-LBL with future solar data will be able to improve over current limits for all NSI parameters except for $\tilde\varepsilon_{\tau\tau}^{u,V}$, for which much stronger limits are obtained from current atmospheric neutrino oscillation experiments (thanks to their much higher energies and baselines). 
    \item[for vector NSI with electrons,] the effect on the detection cross section for solar neutrinos allows to obtain sensitivity to the diagonal parameters individually. Our results indicate that the sensitivity of the combination of DUNE-LBL and solar data is expected to reach $\mathcal{O}(0.01)$ for $\varepsilon_{e\mu}^{e,V}, \varepsilon^{e,V}_{\mu\tau}$ and $\mathcal{O}(0.05)$ for $\varepsilon_{e\tau}^{e,V}$. This leads to an expected improvement over current constraints by a factor that can be as large as an order of magnitude (for $\varepsilon^{e,V}_{e\mu}$). Conversely, the sensitivity to diagonal parameters would remain at the $\mathcal{O}(10-20\%)$, not being able to improve over current limits from Ref.~\cite{Coloma:2023ixt}. The results obtained for DUNE-sol and JUNO-sol (in both cases, in combination with DUNE-LBL) are very similar. 
\end{description}

We have also addressed the dependence of the results for vector NSI on our assumptions regarding systematic uncertainties. For JUNO-sol, the most relevant systematic uncertainty would be that associated to the solar neutrino flux normalization (which, in presence of new interactions, cannot rely on past data using solar neutrino scattering on electrons). For DUNE-sol, the inclusion of a CC sample makes the solar neutrino analysis more resilient against flux uncertainties; in this case, the most relevant systematic uncertainty would be that associated to the CC cross section. At the same time, one of the most important conclusions derived from this work is that the combination of solar neutrino data (at either JUNO or DUNE) with DUNE-LBL data makes our results robust and largely unaffected by our assumptions of systematic uncertainties (including that associated to the CC cross section), contrary to expectation). Figure~\ref{fig:epsD-epsN} shows that this stems from their very different dependence on the fundamental NSI parameters.

If lepton-flavor-violating operators are forbidden, the results for NC-NSI in  the WEFT basis can also be used to derive sensitivity limits for certain SMEFT operators. Unfortunately, we find no chance for improvement over current constraints in this case, since none of the considered experiments is expected to improve over current limits on $\varepsilon_{\tau\tau}^\oplus$. We have also discussed the potential for improvement when lepton-flavor violating operators are included in the SMEFT. Although in this case a dedicated analysis requires the simultaneous inclusion of CC-NSI and NC-NSI generated by the SMEFT operators in the WEFT basis, qualitative arguments allow to make an educated guess as to which operators are more likely to fall outside the reach of the experiments considered here. We conclude that it seems unlikely that either DUNE or JUNO will be able to improve over current constraints on lepton-flavor-violating operators involving $\tau$ flavor; however, for $\mu-e$ flavor-violating operators the panorama looks brighter thanks to the strong sensitivity provided by DUNE-LBL, which largely dominates the determination of $\varepsilon_{e\mu}^{f,V}$ in our analysis. Additional work in this direction is needed in order to determine whether this result will hold once new physics effects in production, propagation and detection are consistently generated by the same SMEFT operator.

The NSI framework can also be used to study the sensitivity to vector (\emph{aka}, $Z^\prime$) mediators, as long as $M_{Z^\prime}\gtrsim 10~\mathrm{MeV}$. We have computed the expected sensitivity to four representative models of this sort, shown in Fig.~\ref{fig:LM}: (i) a $B-L$ model, where oscillation probabilities would remain unaffected and the main sensitivity comes from ES detection, (ii) a $B-3L_e$ model, where both oscillations and detection through ES would be affected; and (iii) $B-3L_\mu$ and $B-3L_\tau$, where only oscillations would be affected. Unfortunately, we find that the sensitivity falls below current bounds for most models and facilities considered. Only in the case of $B-3L_e$ some improvement (albeit modest) may be expected for DUNE-sol. We highlight, however, that this relies on our (somewhat optimistic) assumptions regarding the systematic uncertainties on the CC cross section.

In summary, we highlight the existence of important synergies between different datasets at DUNE and JUNO, which will be key to pinpoint possible new physics signals in the upcoming years. In particular, we have shown how solar neutrino data at DUNE (which can start being collected even before the beam starts operating) and JUNO (which has already started taking data) will be key in order to boost the sensitivity of future long-baseline neutrino oscillation experiments to novel neutrino interactions. The input of reactor neutrino experiments (most notably, Daya Bay and JUNO) will be crucial to achieve this goal since they provide accurate, independent measurements of the neutrino mixing parameters. We also stress that a large sample of atmospheric neutrino data will also be collected at DUNE. It would be interesting to quantify the potential improvement that awaits from the combination of solar, long-baseline and atmospheric neutrino data at DUNE in the context of new physics searches. 

\emph{The results presented here are based exclusively on publicly available information and represent the views of the authors, not those of the DUNE Collaboration as a whole.}

\begin{acknowledgments}
PC is indebted to Michele Maltoni for many insightful discussions about solar neutrinos. We also thank and Enrique Fernandez-Martinez, M.C. Gonzalez-Garcia, Michele Maltoni, Joao Pinheiro and Salvador Urrea for useful discussions, and for sharing their results from past works. ASV thanks Stephen Parke for useful discussions and Fermilab for hospitality during a scientific visit where part of this work was carried out. We acknowledge the use of the LXPLUS cluster at CERN, as well as the Hydra HPC cluster at the IFT. This project has received support from the European Union’s Horizon 2020 research and innovation programme under the Marie Sklodowska-Curie grant agreements No. 860881-HIDDeN and No. 101086085-ASYMMETRY, and from the Spanish Research Agency (Agencia Estatal de Investigación) through Grants IFT Centro de Excelencia Severo Ochoa CEX2020-001007-S and CEX2025-001574-S, funded by MICIU/AEI/10.13039/501100011033 -- the research presented in this publication falls within the research line ``Particle Physics in the Standard Model and Beyond (BSM)''. PC acknowledges support from Grants PID2022-142545NB-C21 (funded by MCIN/AEI/10.13039/501100011033/FEDER, UE), PID2025-171019NB-C21 (funded by MCIN/AEI/10.13039/501100011033) and CNS2023-145338 (funded by MCIN/AEI/10.13039/501100011033 and by “European Union NextGenerationEU/PRTR”). ASV acknowledges support from Grant FPU23/01408 funded by MICIU. This work is partially funded by the European Commission - NextGenerationEU, through Momentum CSIC Programme: Develop Your Digital Talent. We acknowledge HPC support by Emilio Ambite, staff hired under the Generation-D initiative, promoted by Red.es, an organisation attached to the Spanish Ministry for Digital Transformation and Civil Service, for the attraction and retention of talent through grants and training contracts, financed by the Recovery, Transformation and Resilience Plan through the EU Next Generation funds.

\end{acknowledgments}

\appendix{}

\section{Mixing matrix parametrization}
\label{app:Omat}

The conventional parametrization of the PMNS is~\cite{ParticleDataGroup:2020ssz}:
\begin{equation}
U_{\rm PDG} =  
\begin{pmatrix}
 c_{12} c_{13} & c_{13} s_{12} & e^{-i \delta} s_{13} \\
 -c_{23} s_{12} - c_{12} e^{i \delta} s_{13} s_{23} & c_{12} c_{23}-e^{i \delta} s_{12} s_{13} s_{23} & c_{13} s_{23} \\
 s_{12} s_{23} - c_{12} c_{23} e^{i \delta} s_{13} & - c_{12} s_{23}-c_{23} e^{i \delta} s_{12} s_{13} & c_{13} c_{23} \\ 
\end{pmatrix} \label{eq:PMNS}
\end{equation}

In this work, we choose to place the $\delta$ phase in the $2-3$ rotation instead, which leads to 
\begin{equation}
 U_{\rm PMNS} =  
\begin{pmatrix}
 c_{12} c_{13} & c_{13} s_{12} &  s_{13} \\
 -c_{23} s_{12} - c_{12} e^{i \delta} s_{13} s_{23} & c_{12} c_{23}-e^{i \delta} s_{12} s_{13} s_{23} & c_{13} s_{23} e^{i \delta} \\
 s_{12} s_{23} e^{-i \delta}- c_{12} c_{23}  s_{13} & - c_{12} s_{23}e^{-i \delta}-c_{23}  s_{12} s_{13} & c_{13} c_{23} \\
\end{pmatrix} \, .
\end{equation}
However, the neutrino fields can be rephased with an arbitrary transformation without affecting physical observables. It is straightforward to show that $U_{\rm PDG} = P(\delta) \,  U_{\rm PMNS} \, P^*(\delta)$, where 
\begin{equation}
    \label{eq:rephasing}
     P(\delta) = \begin{pmatrix}
         1 & & \\
          & 1 & \\
          & & e^{i\delta}
     \end{pmatrix} \, .
\end{equation}
Thus, the physical interpretation of the vacuum mixing parameters (including $\delta$) is the same in the two parametrizations. However, it should be kept in mind that the rephasing applied in Eq.~\eqref{eq:rephasing} will also affect the matter potential, as:
\begin{equation}
P(\delta)\,  H_{\rm mat} \, P^*(\delta) =   \sqrt{2} G_F N_e(x) \left(
\begin{array}{ccc}
 1 + \mathcal{\tilde E}_{ee}(x) & \mathcal{E}_{e\mu}(x)  & e^{-i \delta} \mathcal{E}_{e\tau}(x)  \\
 \mathcal{E}^*_{e\mu}(x)  & 0 & e^{-i \delta } \mathcal{E}_{\mu\tau}(x) \\
 e^{i \delta } \mathcal{E}^*_{e\tau}(x)  & e^{i \delta } \mathcal{E}^*_{\mu\tau}(x)  & \mathcal{\tilde E}_{\tau\tau}(x) \\
\end{array}
\right) \, .
\end{equation}
Therefore, in order to consistently compare the results obtained with our PMNS parametrization to the ones using the conventional PDG parametrization, the CP-phases of the NSI parameters entering in the $e\tau$ and $\mu\tau$ entries in the potential should be shifted as $\phi \to \phi + \delta$. 

As a final remark, we note that our expressions for $\varepsilon_D, \varepsilon_N$ in Eqs.~\eqref{eq:epsD},~\eqref{eq:epsN} differ from those commonly found in previous literature (e.g. in Refs.~\cite{Gonzalez-Garcia:2013usa, Esteban:2018ppq, Coloma:2023ixt}) due to the different convention used for the location of $\delta$ in the PMNS matrix. Nonetheless, they coincide for $\delta=0$.

\section{Flat direction for long-baseline experiments in the $\tilde\varepsilon_{ee} - \varepsilon_{e\tau}$ plane}
\label{app:degeneracy}

Taking $\Delta_{21} \to 0$ and defining the evolution operator in the vacuum mass basis as $\mathcal{S}$, the transition amplitude for the appearance channel reads 
\begin{equation}
A_{\mu e } = \sum_{i,j} U_{e i} \mathcal{S}_{ij} U_{\mu j}^* = \sum_{i,j} (R_{23} R_{13})_{e i} (e^{-i \hat H L})_{ij} (R_{13}^\dagger R_{23}^\dagger)_{j \mu} ,
\end{equation}
so that $\theta_{12}$ drops out. At linear order in $s_{13}$, the transformation that diagonalizes $\hat H$ is 
\begin{equation}
R_\epsilon \simeq \begin{pmatrix} 1 & -\beta & \gamma\\ \beta & 1 & 0\\ -\gamma & 0 & 1\end{pmatrix} \, ,
\end{equation}
where 
\begin{equation}
\beta \equiv s_{13}t_{23}\,\frac{\tilde\epsilon_{ee}}{1+\tilde\epsilon_{ee}} , \qquad
\gamma \equiv s_{13}\,\frac{V_{\rm CC}}{\Delta_{31}-V_{\rm CC}(1+\tilde\epsilon_{ee})} .
\end{equation}
With this notation, we can write
\begin{equation}
A_{\mu e}  = \sum_i (R_{23} R_{13} R_\epsilon )_{e i}\, e^{-i\lambda_i L}\, ( R_{23} R_{13} R_\epsilon )_{\mu i}^* \, ,
\end{equation}
where $\lambda_i$ are the eigenvalues of $\hat H$. Thus, at this order we obtain
\begin{align}
A_{\mu e} \simeq & \left[c_{23}\,\beta - s_{23}\left(s_{13}+\gamma\right)\right]e^{-i\lambda_1 L} - c_{23}\,\beta\, e^{-i\lambda_2 L} + s_{23}\left(s_{13}+\gamma\right)e^{-i\lambda_3 L} \nonumber \\
\simeq & s_{13}s_{23}\left[\frac{\tilde\epsilon_{ee}}{1+\tilde\epsilon_{ee}}\left(e^{-i\phi_m }-1\right) + \frac{\Delta_{31} - V_{\rm CC}\tilde\epsilon_{ee}}{\Delta_{31}-V_{\rm CC}(1+\tilde\epsilon_{ee})}\left(e^{-i\phi_3 }-e^{-i\phi_m }\right)\right] \, , 
\label{eq:Afull}
\end{align}
where $ \phi_m$ and $\phi_3$ are the phases associated to the matter and vacuum parts of the amplitude:
\begin{equation}
\begin{split}
\phi_m = & \lambda_1 L = (1 + \tilde\epsilon_{ee}) V_{\rm CC} L \equiv \phi_{m,0} (1 + \tilde\epsilon_{ee}) \, ,\\
\phi_3 = & \lambda_3 L = \Delta_{31} L \, ,
\end{split}
\end{equation}
and $\phi_{m,0} \equiv V_{\rm CC} L$ is the matter phase in the SM. 
Note that, in the SM limit ($\tilde\epsilon_{ee}=0$), this reduces to the standard result, 
\begin{equation}
A_{\mu e}^{\rm SM} \simeq s_{13}s_{23}\,\frac{\Delta_{31}}{\Delta_{31}-V_{\rm CC}}\left(e^{-i\phi_3}-e^{-i\phi_{m,0}}\right) .\label{eq:ASMfact}
\end{equation}

Upon substitution into Eq.~\eqref{eq:Afull} we finally obtain:
\begin{equation}
\begin{split}
\delta A_{\mu e} \equiv A_{\mu e} - A_{\mu e}^{\rm SM} \simeq s_{13}s_{23}\,\frac{\Delta_{31}}{\Delta_{31}-V_{\rm CC}}\bigg\{ & r\,\kappa\left[r\left(e^{-i\phi_3}-1\right) - \frac{e^{-i\phi_m}-1}{1+\tilde\epsilon_{ee}}\right] \\
& - i\phi_{m,0}\int_0^1 \left(e^{-i\phi_{m,0} z}-e^{-i\phi_m z}\right) dz\bigg\} ,\label{eq:diffSM}
\end{split}
\end{equation}
where we have defined 
\begin{equation}
r\equiv \frac{\phi_{m,0}}{\phi_3} = \frac{V_{\rm CC}}{\Delta_{31}}\, ;  \qquad \kappa \equiv \frac{\tilde\epsilon_{ee}}{1-r(1+\tilde\epsilon_{ee})} ,
\end{equation}
and we have used $(e^{-i\phi}-1)=-i\phi\int_0^1 e^{-i\phi z}\,dz$. 
Analytically, since $|e^{-ia}-e^{-ib}|\le|a-b|$, we obtain an upper bound for the last term in Eq.~\eqref{eq:diffSM}:
\begin{equation}
\left|\phi_{m,0}\int_0^1 \left(e^{-i\phi_{m,0} z}-e^{-i\phi_m z}\right) dz\right| \le \frac{|\tilde\epsilon_{ee}|\,\phi_{m,0}^2}{2} ,\label{eq:bound}
\end{equation}
which holds for any $\phi_{m,0}$ and $\tilde\epsilon_{ee}$, since no perturbative expansion is needed on either of the two. Replacing the integral in Eq.~\eqref{eq:diffSM} by its upper bound, Eq.~\eqref{eq:bound}, gives the result in the main text, Eq.~\eqref{eq:diff-upperbound}.

\section{Charged-current cross section formulae}
\label{app:CCxsec}

Our CC cross section implementation follows Ref.~\cite{Capozzi:2018dat}. We refer the interested reader to Ref.~\cite{Capozzi:2018dat, Hajjar:2026oka} for details, while here we simply summarize the main ingredients that go into the CC cross section computation. 

The CC cross section for electron neutrinos in Argon is obtained adding up the contributions for all allowed transitions from the ground state of an Argon nucleus to the excited states of $^{40}\mathrm{K}$, see e.g. Refs.~\cite{Bhattacharya:2009zz,Ormand:1994js}: 
\begin{equation}
\sigma (E_\nu) = \sum_i \frac{G_{F, \beta}^2 \left| V_{ud} \right|^2}{\pi}
\left| \mathcal{M}_{o \rightarrow i} \right|^2
E_e^i \, p_e^i \, F(Z,E_e^i).
\label{eq:CC_cross_section}
\end{equation}
where $G_F$ is the Fermi constant, $E_e$ and $p_e$ stand for the electron energy and momentum, and $F(Z, E^i_e)$ is the Fermi function. The matrix element of each of the transitions read
\begin{equation}
   \left| \mathcal{M}_{o \rightarrow i} \right|^2 = B_i(F) + B_i(GT) \, ,
\end{equation}
where $B_i(F)$ and $B_i(GT)$ correspond to the strength of Fermi and Gamow-Teller transitions, respectively. For each transition, the electron recoil energy is related to the neutrino energy through $T^i_e = E_\nu - \Delta E_i - Q_{\rm gs}$, where $\Delta E_i$ is the energy above the $\ce{^{40}K}$ ground state, and $Q_{\rm gs} = 1.504$~MeV is the interaction threshold. The corresponding values of $\Delta E_i, B_i(F)$ and $B_i(GT)$ can be found in Tab.~I in App.~A in Ref.~\cite{Capozzi:2018dat}.  

\section{Sensitivity to solar neutrino parameters in absence of NSI}
\label{app:sens-solarparams}

Our simulations for DUNE-sol and JUNO-sol closely follow Refs.~\cite{Capozzi:2018dat} and~\cite{JUNO:2020hqc}, respectively. We have checked that, for the same input values of the oscillation parameters and for the same assumptions of systematic uncertainties (in particular, those regarding the solar fluxes and CC cross section), our numerical simulations are able to reproduce their results up to very good accuracy. Nonetheless, the sensitivities to these parameters gets severely degraded when the assumptions on the solar neutrino flux and CC cross section uncertainties are relaxed with respect to the assumed values in Ref.~\cite{Capozzi:2018dat, JUNO:2020hqc} (see Sec.~\ref{sec:chi2} for details justifying our choice). Therefore, in this appendix we provide the resulting sensitivities to the solar oscillation parameters in absence of NSI effects, and for our default implementation of systematic errors, to ease the comparison against previous literature.  
\begin{figure}[t]
    \centering
    \includegraphics[width=\linewidth]{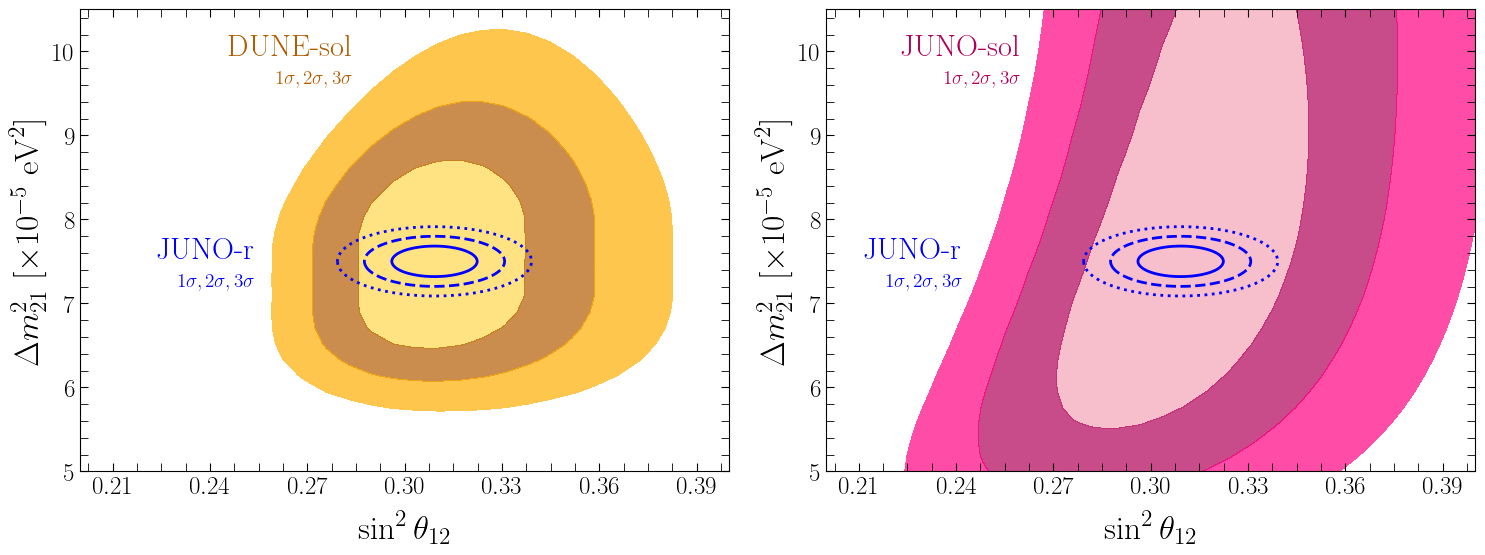} 
    \caption{ Sensitivity regions for the solar oscillation parameters obtained from the solar neutrino analysis alone and in the absence of new physics effects. Results are shown for an exposure of 200~\ktyr for each experiment, and for our default assumptions regarding systematic uncertainties (see Secs.~\ref{sec:simulation} and~\ref{sec:chi2} for details). For comparison, blue lines show the results for JUNO reactor data (60 days), which dominate current sensitivity to solar neutrino parameters. 
    \label{fig:sens-solar-params}}
\end{figure}

Figure~\ref{fig:sens-solar-params} shows our results using only solar neutrino data, for our default implementation of systematic uncertainties and backgrounds. We see that in this case DUNE-sol will have a better sensitivity than JUNO-sol in this plane, thanks to the combination of ES and CC signals. Bearing the differences in true oscillation parameters, our contours for DUNE-sol are significantly wider in the $\sin^2\theta_{12}$ direction due to our more conservative assumption of CC cross section systematic uncertainties. We highlight that, if NSI are turned on, no sensitivity to the solar parameters is obtained and practically the whole plane shown in Fig.~\ref{fig:sens-solar-params} is allowed at $1\sigma$ CL, for any of the two experiments. Figure~\ref{fig:sens-solar-params} also shows that the precision obtained from current JUNO reactor data (JUNO-r, blue lines) already supersedes the expected sensitivity at both JUNO-sol and DUNE-sol in this plane. For this reason, in our simulations we always include a prior on the solar neutrino parameters from JUNO-r: this severely constrains the values of the standard parameters, and allows DUNE-sol and JUNO-sol to constrain the size of the BSM effects in the fit.

\section{Implementation and impact of the day-night asymmetry on the results}
\label{app:DN}
At night, solar neutrinos traverse the Earth and experience matter effects in their propagation. Their trajectory can be parametrized by the nadir angle, $\eta$, measured with respect to the detector latitude. The propagation length is given by $L = 2R_\oplus \cos \eta$, where $R_\oplus$ stands for the Earth radius. Thus, neutrinos traverse the whole Earth for $\eta = 0$ (in the middle of the night) whereas $\eta = \pi/2, 3\pi/2$ correspond to dawn and sunset, respectively. 

\begin{figure}[t]
    \centering
    \includegraphics[width=0.45\linewidth]{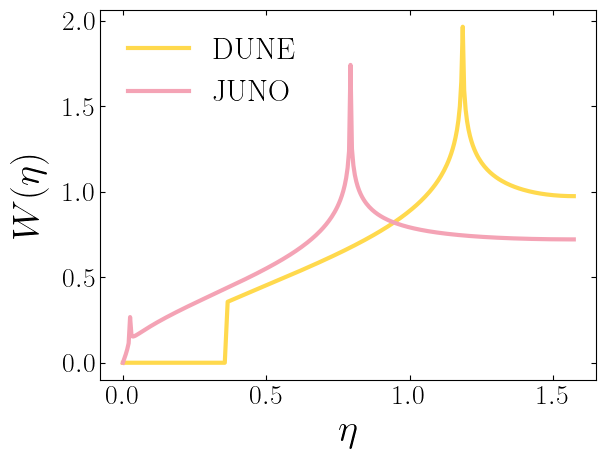}     \includegraphics[width=0.45\linewidth]{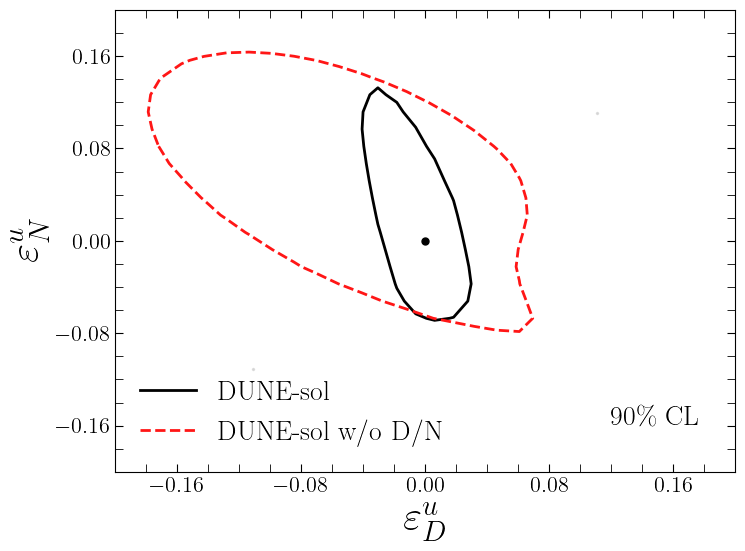} 
    \caption{Left panel: relative weight of the different neutrino trajectories for DUNE (yellow) and JUNO (pink) latitudes, as a function of the nadir angle $\eta$. Right panel: DUNE-sol sensitivity to two-family NSI parameters, at 90\% CL. The inclusion of the day-night asymmetry (black solid line) significantly improves the sensitivity when compared to results obtained when it is neglected (red dashed line).
   \label{fig:day-night}}
\end{figure}

The evolution matrix related to the propagation inside the Earth can be decomposed as the product of constant-density propagation for each one of the $19$ layers in which we divided the Earth density, modeled by the PREM profile~\cite{Dziewonski:1981xy}. 
For solar neutrinos, the third eigenstate decouples and we can describe the evolution in terms of a two-family approximation. For each layer $j$, we can write the corresponding evolution operator as
\begin{equation}
    \Tilde{\mathcal{S}}^{2 \times 2}_j = R(\theta_{j, \rm{NSI}}) \begin{pmatrix}
        1 & 0 \\
        0 & e^{-i\Delta_{j} L_j }
    \end{pmatrix} R^T(\theta_{j, \rm{NSI}}),
\end{equation}
where $\Delta_j = \frac{\Delta m^2_{j, \rm NSI}}{2E_\nu}$ and $L_j$ is the propagation length inside the layer. The effective mass splitting $\Delta m^2_{j, \rm NSI}$ and the effective mixing angle $\theta_{j, \rm{NSI}}$ are computed with Eqs.~\eqref{eq:Deltam_NSI},~\eqref{eq:thetaM}, and both depend on the average value of the matter density in the layer.
For a given trajectory, the evolution matrix in the Earth is the product of the propagation in all crossed layers
\begin{equation}
    \Tilde{\mathcal{S}}^{2 \times 2}_\oplus (\eta) = \Tilde{\mathcal{S}}^{2 \times 2}_N \Tilde{\mathcal{S}}^{2 \times 2}_{N-1} \dots \Tilde{\mathcal{S}}^{2 \times 2}_1 \dots \Tilde{\mathcal{S}}^{2 \times 2}_{N-1}\Tilde{\mathcal{S}}^{2 \times 2}_N,
\end{equation}
where $N$ is the number of layers crossed, which depends on the trajectory.
Recall that to compute the density matrix for propagation inside the Earth, Eq.~\eqref{eq:rho-earth}, we need to change basis accordingly, 
\begin{equation}
    \mathcal{S_\oplus} (\eta) = O  \tilde{\mathcal{S}}_\oplus^{3 \times 3} (\eta) R^T_{12},
\end{equation}
where $\Tilde{\mathcal{S}}_\oplus^{3 \times 3} (\eta)$ contains $ \Tilde{\mathcal{S}}^{2 \times 2}_\oplus (\eta)$ in the 1-2 subblock while the evolution of the third neutrino eigenstate simply gets a phase, $e^{-i\Delta_{31} L(\eta)}$. 
Finally, the density matrix is averaged over nadir angle bins of width $\Delta \eta_k$: 
\begin{equation}
    \langle \rho_{\oplus} (\Delta \eta_k) \rangle = \int^{\eta_{k+1}}_{\eta_k} \rho_{\oplus} (\eta) W(\eta) d \eta, 
\end{equation}
where $W(\eta)$ is the relative weight for each trajectory and depends on the experiment latitude~\cite{Lisi:1997yc}, as shown in the left panel of Fig.~\ref{fig:day-night} for both DUNE and JUNO.

Even though the day-night asymmetry is irrelevant at low neutrino energies and just amounts to a few percent difference on the survival probability at high energies (see Fig.~\ref{fig:Pee}), it offers an additional avenue to probe BSM effects. The right panel of Figure~\ref{fig:day-night} shows the 90\% CL regions for DUNE-sol, using the effective parametrization in two families, for NSI with up quarks and for two different cases. The dashed red line shows the results obtained when the day-night asymmetry is neglected, and thus NSI with up quarks only affect neutrino propagation in the Sun. Conversely, the results for our baseline analysis (where the day-night asymmetry is properly included) are given by the solid black line. In this case, NSI further modify the propagation inside the Earth, resulting in a significant enhancement of the sensitivity.

\clearpage
\bibliographystyle{JHEPmod}
\bibliography{biblio}
\end{document}